\documentclass[
    reprint,
    superscriptaddress,
    amsmath, amssymb,
    aps, pra
]{revtex4-2}

\AtBeginDocument{
  \binoppenalty=10000 % binary operators like +, -, =
  \relpenalty=10000   % relation operators like =, <, >
}

\usepackage{mathtools}

\usepackage{orcidlink}

\usepackage{graphicx}
\usepackage[caption=false]{subfig}

\makeatletter
\newcommand{\midlarge}{%
  \normalsize
  \dimen0=\f@size pt
  \dimen2=\baselineskip
  \large
  \advance\dimen0 by \f@size pt
  \divide\dimen0 by 2
  \advance\dimen2 by \baselineskip
  \divide\dimen2 by 2
  \edef\midlarge@size{\strip@pt\dimen0}%
  \edef\midlarge@skip{\strip@pt\dimen2}%
  \fontsize{\midlarge@size}{\midlarge@skip}\selectfont
}
\makeatother
\DeclareCaptionFont{midlarge}{\midlarge}

\usepackage{hyperref}
\hypersetup{
  colorlinks=true,
  linkcolor=black,
  citecolor=blue,
  urlcolor=blue
}
\usepackage[capitalise,nameinlink]{cleveref}

\crefname{section}{Sec.}{Secs.}
\Crefname{section}{Section}{Sections}
\crefname{appendix}{Appendix}{Appendices}
\Crefname{appendix}{Appendix}{Appendices}
\crefname{supp}{Sec.}{Secs.} 
\Crefname{supp}{Section}{Sections} 
\newcommand{\citeRef}[1]{Ref.~\cite{#1}}

\newcommand{\dd}{\mathrm{d}}
\newcommand{\kb}{k_B}
\newcommand{\veff}{v^{\mathrm{eff}}}
\newcommand{\sigmarel}{\sigma_{\mathrm{rel}}}
\newcommand{\lambdaCrit}{\lambda_{\mathrm{crit}}}
\newcommand{\lambdaF}{\lambda_{F}}

\usepackage{xparse} % Used for "NewDocumentCommand" allowing multiple optional arguments
\NewDocumentCommand{\intd}{m g g}{\int\IfValueT{#2}{_{#2}}\IfValueT{#3}{^{#3}} \dd #1 \, }
\newcommand{\dr}[2][]{#2\if\relax#1\relax\else_{#1}\fi^{\mathrm{dr}}}
\DeclareMathOperator{\arcosh}{arcosh}
\DeclareMathOperator{\id}{id}
\DeclareMathOperator{\sign}{sign}
\newcommand{\braket}[1]{\langle #1 \rangle}

\usepackage[normalem]{ulem}
\usepackage{xcolor}

\begin{document}

% Date
\date{\today}

% Title
\title{When can the evolution of a finite-temperature Lieb-Liniger gas be approximated by Euler hydrodynamics?}

% Authors
\author{C. Dittrich\orcidlink{0009-0005-1636-521X}}
\affiliation{School of Mathematics and Physics, University of Queensland, Brisbane, Queensland 4072, Australia}

\author{R. S. Watson\orcidlink{0000-0002-3243-2110}}
\affiliation{School of Mathematics and Physics, University of Queensland, Brisbane, Queensland 4072, Australia}

\author{E. Laird\orcidlink{0000-0002-4335-8980}}
\affiliation{School of Mathematics and Physics, University of Queensland, Brisbane, Queensland 4072, Australia}
\affiliation{Quantum Systems Unit, Okinawa Institute of Science and Technology Graduate University, Onna, Okinawa 904-0495, Japan}

\author{K. V. Kheruntsyan\orcidlink{0000-0001-5813-3621}}
\affiliation{School of Mathematics and Physics, University of Queensland, Brisbane, Queensland 4072, Australia}

\begin{abstract}

Conventional Euler hydrodynamics (CHD) describes inviscid fluids using conservation laws for particle number, momentum, and energy; its linearized dynamics supports two sound waves and a stationary entropy wave. 
In contrast, integrable quantum systems possess infinitely many conserved charges, and their linearized generalized hydrodynamics (GHD) generates a continuous family of rapidity-resolved normal modes, each propagating ballistically with its own effective velocity.
Although GHD supersedes CHD in such systems, CHD is considerably simpler; we therefore ask when does it capture---as an approximate theory---the finite-temperature Euler-scale dynamics of a one-dimensional Bose gas described by the integrable Lieb-Liniger model.
First, we show that the stationary entropy wave of CHD has no GHD counterpart: an isobaric perturbation initially at rest remains stationary in CHD but evolves in GHD. 
The entropy-wave fraction, \( R \), measures the weight that CHD assigns to this stationary mode and can be evaluated for any weak perturbation of the thermal state. 
For a density pulse prepared at uniform temperature, we find that \( R = 1 - c_L / c_P \), where \( c_L \) and \( c_P \) are the specific heat capacities at constant length and pressure. 
Turning to the sound-wave component, at low temperatures, the same pulse excites two narrow packets of GHD modes that propagate as sound waves. 
The relative standard deviation, \( \sigmarel \), of the velocities within each packet sets the distance it travels, in units of its initial width, before ballistic broadening becomes appreciable.
Both \( \sigmarel \) and \( R \) admit low-temperature expressions in terms of the Luttinger liquid parameter \( K \), allowing them to be determined without solving the full GHD equations.
These results reveal the scalings \( \sigmarel \propto T \) and \( R \propto T^2 \).
Furthermore, we find that \( \sigmarel \simeq \sqrt{R} / 2 \) to leading order, which allows us to estimate the velocity spread from equilibrium heat capacities.
Comparing both measures across interaction strengths and temperatures, we find that CHD accurately describes sound propagation up to substantially higher temperatures in the strongly interacting gas than in the weakly interacting gas.

\end{abstract}

\maketitle

\section{Introduction}

Hydrodynamics is one of the oldest and most successful frameworks for describing many-body dynamics~\cite{Euler_PrincipiaMotusFluidorum,Navier_MmoireLoisMouvement,Stokes_TheoriesInternalFriction}, with applications ranging from astrophysical flows~\cite{Straub_NumericalExperimentsStationary} to microfluidic devices~\cite{Lauricella_ComputationalMethodsInertial}.
Hydrodynamics has become a cornerstone of both fundamental~\cite{Dimant_DerivingImprovedPlasma} and applied sciences~\cite{Vallis_GeophysicalFluidDynamics,Morris_ComputationalFluidDynamics,Zhang_FullyImplicitMethod,Zhang_TurbulenceModelingEffects,Mani_PerspectiveStateAerospace}. The central assumption underlying hydrodynamics is local equilibration.
Rather than resolving the motion of individual particles, hydrodynamic theories describe the evolution of coarse-grained fluid elements that contain sufficiently many particles over sufficiently large timescales that frequent collisions erase microscopic information and drive each fluid element towards a local equilibrium state, allowing the system to be characterized by a small set of macroscopic fields~\cite{Spohn_LargeScaleDynamics}.
The resulting equations depend only on a limited number of conservation laws and equations of state, enabling a remarkably economical description of emergent large-scale behavior.
In conventional Euler hydrodynamics (CHD)~\cite{Bird_TransportPhenomena}, this leads to a description of inviscid fluids in terms of particle, momentum, and energy densities, together with their associated conservation laws.
At leading order, the resulting dynamics are dissipationless and entropy is transported purely by advection.
Dissipative processes such as viscosity and thermal conductivity only enter at higher order through Navier-Stokes corrections~\cite{Navier_MmoireLoisMouvement,Stokes_TheoriesInternalFriction}.

Ultracold atomic gases provide an exceptional platform for testing fundamental theories as their interaction strength, temperature, and dimensionality can be controlled with high precision.
In particular, one-dimensional (1D) Bose gases have emerged as paradigmatic quantum fluids for studying non-equilibrium dynamics, transport, and thermalization~\cite{Kinoshita_QuantumNewtonsCradle,Doyon_GeneralizedHydrodynamicsPerspective}.
Numerous experiments have revealed that these systems often remain close to integrable on experimentally relevant timescales.
Integrability challenges one of the fundamental premises of conventional hydrodynamics.
Instead of retaining only a small number of conservation laws, integrable systems possess infinitely many conserved charges, profoundly constraining their evolution and altering the structure of hydrodynamics in a qualitative manner.
As a consequence, local relaxation does not lead to the conventional Gibbs ensemble but to the so-called generalized Gibbs ensemble~\cite{Jaynes_InformationTheoryStatistical,Rigol_RelaxationCompletelyIntegrable}.
Accordingly, the appropriate large-scale description here is provided by generalized hydrodynamics (GHD)~\cite{CastroAlvaredo_EmergentHydrodynamicsIntegrable,Bertini_TransportOutEquilibrium}, which incorporates the full hierarchy of conservation laws.
Since its introduction, GHD has achieved remarkable success in describing experiments~\cite{Schemmer_GeneralizedHydrodynamicsAtom,Malvania_GeneralizedHydrodynamicsStrongly,Bouchoule_GeneralizedHydrodynamicsOne,Kerr_TheoryGeneralisedHydrodynamics} and numerical simulations~\cite{Watson_BenchmarksGeneralizedHydrodynamics} of 1D quantum gases.

Although weak integrability breaking ultimately drives ultracold atomic gases towards thermal equilibrium, the associated relaxation times are typically much longer than the timescales of the collective dynamics of interest~\cite{Friedman_DiffusiveHydrodynamicsIntegrability,Durnin_NonequilibriumDynamicsWeakly,Santra_CrossoverGeneralizedConventional}.
Consequently, macroscopic evolution is effectively reversible, entropy is advected rather than produced, and the system does not relax towards global thermal equilibrium on typical experimental timescales~\cite{Kinoshita_QuantumNewtonsCradle,CastroAlvaredo_EmergentHydrodynamicsIntegrable}.
While ordinary fluids under ambient conditions generally require dissipative corrections captured by the Navier-Stokes equations~\cite{Rapp_MicrofluidicsModelingMechanics}, cold atomic gases can often be described accurately as nearly dissipationless fluids~\cite{Urichuk_NavierStokesEquations}.
Diffusive contributions are present in integrable systems~\cite{DeNardis_HydrodynamicDiffusionIntegrable} but remain subleading on the scales considered here~\cite{Moller_IdentifyingDiffusiveLength}.
We therefore neglect dissipative corrections and focus on the Euler scale throughout this work. 

The limitations of CHD at the Euler scale are illustrated by finite-temperature atom-chip experiments~\cite{Schemmer_GeneralizedHydrodynamicsAtom}.
Following release from a double-well potential, GHD reproduced the measured density evolution, whereas CHD predicted two pronounced density waves absent from the data. 
This discrepancy was attributed to the development of locally nonthermal rapidity distributions during the expansion.

Nevertheless, CHD remains accurate in several important regimes.
It is well established that GHD reduces to CHD at zero temperature before shocks form~\cite{Doyon_LargeScaleDescription}, and many experimentally relevant situations remain accurately described by conventional hydrodynamic approaches.
In particular, the Gross-Pitaevskii regime and other low-temperature limits are routinely analyzed in terms of density and velocity fields without requiring a full description~\cite{Pitaevskii_BoseEinsteinCondensation,Madelung_QuantentheorieHydrodynamischerForm,Kulkarni_HydrodynamicsColdAtomic}.
At low but finite temperatures, thermal broadening near the sound fronts has also been derived for transport between two initially distinct thermal states~\cite{Bertini_UniversalBroadeningLight}. 
These examples of agreement and disagreement motivate a natural and fundamental question:
given that the GHD theory of an integrable system respects the infinitely many conserved charges, under what conditions can its dynamics nevertheless be faithfully represented by the much smaller set of conserved charges contained in CHD? Beyond its conceptual significance, this question is also of considerable practical importance.
While GHD provides a complete Euler-scale description, its implementation requires evolving an entire quasiparticle distribution and solving for state-dependent self-consistent scattering effects~\cite{CastroAlvaredo_EmergentHydrodynamicsIntegrable,Bertini_TransportOutEquilibrium}.
By contrast, CHD involves only a small number of hydrodynamic fields and can be solved and interpreted much more easily.

In this work, we investigate the relation between CHD and GHD from the perspective of the excitation spectra of their respective eigenmodes and address the following simple question: 
How far can a density perturbation travel before the two descriptions give visibly different profiles?
Linearized CHD possesses three normal modes: two propagating sound waves and a non-propagating entropy wave~\cite{Landau_FluidMechanics}.
Linearized GHD, by contrast, contains a continuous spectrum of excitation modes~\cite{CastroAlvaredo_EmergentHydrodynamicsIntegrable}.
Understanding how these fundamentally different structures could exhibit similar excitation spectra provides a natural framework for studying the emergence and breakdown of CHD in integrable systems.

Using a 1D Bose gas described by the integrable Lieb-Liniger model~\cite{Lieb_ExactAnalysisInteracting,Lieb_ExactAnalysisInteracting_1} as a paradigmatic example, we demonstrate that the entropy wave of CHD has no counterpart in GHD, leading to a qualitative distinction between the two descriptions.
Building on this observation, we introduce a thermodynamic measure \( R \), which quantifies the weight of the entropy wave in CHD. 
For an initial pure density perturbation, we find \( R = 1 - c_L / c_P \), where \( c_L \) and \( c_P \) are the specific heat capacities at constant length and pressure.

At the same time, we show that small density perturbations, at low and uniform temperature, excite only two strongly localized portions of the continuous GHD spectrum over a broad parameter range, causing the infinitely many GHD modes to behave effectively as the sound-wave sector of CHD.
We find that the relative spread of velocities within either propagating packet obeys \( \sigmarel \simeq \tfrac{1}{2} \sqrt{1 - c_L / c_P} \) to leading order at low temperature. 
A pulse of initial width \( \ell \) travels a distance of order \( \ell / \sigmarel \) before ballistic broadening becomes comparable to its initial width.

The paper is organized as follows. We first introduce the Lieb-Liniger model and the two hydrodynamic descriptions in \cref{s:background}. 
After reviewing sound and entropy waves in CHD in \cref{s:CHD}, we turn to GHD: in \cref{s:entropyGHD} we examine the stationary entropy mode, and in \cref{s:soundGHD} we follow a propagating density pulse. 
In \cref{s:comparison} we compare the two measures of CHD applicability and illustrate their use in a simulation. 
The appendices give the mode decomposition in CHD, the low-temperature derivations of both measures, and the CHD equations used in the simulations. 
The Supplemental Material~\cite{SuppMatEulerApp} gives further details on the thermodynamic identities, thermal states, and linear-response functions used in these calculations.

\section{Lieb-Liniger model and hydrodynamics}
\label{s:background}

For our analysis, we consider the Lieb-Liniger model~\cite{Lieb_ExactAnalysisInteracting,Lieb_ExactAnalysisInteracting_1} describing a 1D gas of \( N \) identical bosons of mass \( m \), confined to a uniform ring of length \( L \), at particle number density \( n = N / L \), and interacting via repulsive contact interactions of strength \( g \).
Its Hamiltonian reads
\begin{equation}
    H = - \frac{\hbar^2}{2m} \sum_{i=1}^{N} \frac{\partial^2}{\partial x_i^2} + g \sum_{i>j}^N \delta (x_i - x_j).
    \label{eq:eLiebLiniger}
\end{equation}
Owing to its integrability, the equilibrium properties of such a gas can be found using the thermodynamic Bethe ansatz~\cite{Yang_ThermodynamicsOneDimensionalSystem,Mossel_GeneralizedTBAGeneralized}. 

To describe the large-scale dynamics of the 1D Bose gas, we adopt a hydrodynamic perspective.
Instead of tracking individual particles, we partition the system into coarse-grained fluid cells that are large on microscopic scales yet small compared with macroscopic variations.
Every conserved macroscopic charge \( Q_i \) is recovered by integrating over its local, space- and time-dependent charge density \( q_i(x,t) \) via \( Q_i = \intd{x} q_i(x,t) \).
Each charge density \( q_i(x,t) \) satisfies a continuity equation
\begin{equation}
    \partial_t q_i(x,t) + \partial_x j_i(x,t) = 0,
\end{equation}
where \( j_i(x,t) \) is its associated current density.
The resulting hydrodynamic description is known as generalized hydrodynamics (GHD)~\cite{CastroAlvaredo_EmergentHydrodynamicsIntegrable,Bertini_TransportOutEquilibrium}.

Local equilibration, constrained by the infinite set of conserved charges, leads to a local generalized Gibbs ensemble~\cite{Jaynes_InformationTheoryStatistical,Rigol_RelaxationCompletelyIntegrable} within each fluid cell.
The many-body eigenstates can be described in terms of quasiparticles  labelled by rapidities \( \lambda \)~\cite{Lieb_ExactAnalysisInteracting}, which here have the dimension of velocity.
In the thermodynamic limit, the rapidities form a continuous distribution.
A macroscopic state is fully specified by the quasiparticle density \( f_p(\lambda; x,t) \) (where the subscript \( p \) stands for ``particles'' as opposed to the density of ``holes'', \( f_h(\lambda; x,t) \)), from which all conserved charge densities can be reconstructed by weighting this distribution with their single-particle eigenvalue \( h_i(\lambda) = m \lambda^i / i! \) associated with charge \( Q_i \),
\begin{equation}
    q_i(x,t) = \intd{\lambda} h_i(\lambda) f_p(\lambda;x,t) .
    \label{e:ghdCharges}
\end{equation}
Equivalently, the macroscopic state may be characterized by the filling function
\begin{equation}
    \vartheta(\lambda;x,t) = \frac{f_p(\lambda;x,t)}{f(\lambda;x,t)}, 
    \qquad 
    0 \le \vartheta(\lambda;x,t) \le 1 ,
    \label{e:fillingFunction}
\end{equation}
which measures the local occupation fraction of the available density of states \( f(\lambda;x,t) = f_p(\lambda;x,t) + f_h(\lambda;x,t) \). 

A remarkable feature of GHD is that the infinite set of continuity equations can be rewritten as a single advection equation for the filling function~\cite{CastroAlvaredo_EmergentHydrodynamicsIntegrable,Bertini_TransportOutEquilibrium,Doyon_NoteGeneralizedHydrodynamics}
\begin{align}
    \partial_t \vartheta(\lambda;x,t) + \veff(\lambda;x,t) \partial_x \vartheta(\lambda;x,t) & \notag\\
    = ( \partial_x V(x) ) ( \partial_\lambda \vartheta(\lambda;x,t) ) / m &,
    \label{e:ghdTimeEvol}
\end{align}
where \( \veff(\lambda;x,t) \equiv \veff(\vartheta(\lambda;x,t)) \) is the state-dependent effective velocity. 
The effective velocity describes the propagation of a quasiparticle through the many-body background, accounting for the cumulative trajectory shifts arising from two-body scattering phase shifts. 
Furthermore, we have included the possibility of having an additional external potential, \( V(x) \), through the nonzero right-hand-side term in \cref{e:ghdTimeEvol}, which breaks the integrability of the Lieb-Liniger Hamiltonian~\eqref{eq:eLiebLiniger}, yet GHD continues to apply for weak integrability breaking~\cite{Doyon_NoteGeneralizedHydrodynamics,Bastianello_HydrodynamicsWeakIntegrability}.
The currents associated with the conserved charges are given by
\begin{equation}
    j_i(x,t) = \intd{\lambda} \veff(\lambda;x,t) h_i(\lambda) f_p(\lambda;x,t) .
    \label{e:ghdCurrent}
\end{equation}

Conventional Euler hydrodynamics (CHD)~\cite{Bird_TransportPhenomena,Pethick_BoseEinsteinCondensation}, by contrast, retains only three conserved charges.
Conservation of particle number, \( N = Q_0 / m \), yields the continuity equation
\begin{equation}
    \partial_{t} n(x,t) + \partial_{x} j(x,t) = 0 ,
    \label{e:eulerN}
\end{equation}
where \( n(x,t) \) and \( j(x,t) \) denote the local particle density and particle current density, respectively.
Conservation of momentum, \( m J = Q_1 \), leads to the Euler equation
\begin{align}
    m [ \partial_{t} j(x,t) + \partial_{x} ( v(x,t) j(x,t) ) ] &\notag \\
    = -\partial_{x} P(x,t) - n(x,t) \partial_x V(x) &,
    \label{e:eulerJ}
\end{align}
where \( P(x,t) \) is the thermodynamic pressure and \( v(x,t) = j(x,t) / n(x,t) \) is the fluid's bulk velocity.
Finally, the conservation of total energy (the kinetic energy of the center of mass plus the internal energy), \( E = Q_2 \), gives
\begin{align}
    \partial_t e(x,t) + \partial_x ( v(x,t) e(x,t) ) & \notag \\
    = - \partial_x ( v(x,t) P(x,t) ) - j(x,t) \partial_x V(x) & ,
    \label{e:eulerE}
\end{align}
where \( e(x,t) \) denotes the total energy density.
Closing the hydrodynamic equations requires a thermodynamic equation of state (EoS) relating the pressure to the conserved charges, \( P(x,t) = P( n(x,t), u(x,t) ) \), where we introduced the internal energy density \( u(x,t) = e(x,t) - m j^2(x,t)/2n(x,t) \).
Consequently, CHD evolution is restricted to states that remain close to local thermal equilibrium.
A meaningful comparison between CHD and GHD requires initial states that can be represented in both descriptions. 
We therefore restrict our analysis to thermal initial conditions and compare their subsequent time evolution.

For the GHD description, the thermal initial states are constructed using Yang-Yang's thermodynamic Bethe ansatz~\cite{Yang_ThermodynamicsOneDimensionalSystem}; details are provided in \cref{s:suppGHD} of \citeRef{SuppMatEulerApp}. 
Such thermal states are conveniently characterized by the dimensionless interaction strength~\( \gamma \) and the dimensionless temperature~\( \tau \):
\begin{equation}
    \gamma = \frac{mg}{\hbar^2n} ,
    \qquad
    \tau = \frac{T}{T_d} = \frac{2 m \kb T}{\hbar^2 n^2} ,
    \label{e:dimlessParameter}
\end{equation}
where \( T_d = \hbar^2 n^2 / 2 m k_B \) is the temperature of quantum degeneracy~\cite{Kheruntsyan_PairCorrelationsFinite}.

\section{Sound and entropy waves in conventional hydrodynamics}
\label{s:CHD}

To quantify the structural difference between CHD and GHD, we compare the normal modes of their linearized theories.
In the linear-response regime, we consider small perturbations around a homogeneous thermal background.
In the following, quantities preceded by \( \delta \) denote perturbations, whereas quantities without this prefix denote the value at the background state.
As we are analyzing the behavior in a uniform ring, with \( V(x) = \mathrm{const.} \), Galilean invariance allows us to work without loss of generality in the center-of-mass frame, \( v = 0 \).
The structure of CHD becomes most transparent when \cref{e:eulerN,e:eulerJ,e:eulerE} are reformulated by a straightforward thermodynamic change of variables from perturbations \( (\delta n(x,t), \delta j(x,t), \delta e(x,t)) \) to perturbations of pressure \( \delta P(x,t) \), bulk velocity \( \delta v(x,t) \) and specific entropy \( \delta s(x,t) \) (entropy per unit mass)
\begin{align}
    & \partial_t \delta P(x,t) + m n c_s^2 \partial_x \delta v(x,t) = 0 , \label{e:eulerP} \\
    & m n \partial_t \delta v(x,t) + \partial_x \delta P(x,t) = 0 , \label{e:eulerV} \\
    & \partial_t \delta s(x,t) = 0 \label{e:eulerS} ,
\end{align}
where \( c_s^2 = (\partial P / \partial n )_s / m \)~\cite{Landau_FluidMechanics} is the speed of sound of the background state (see \cref{s:suppCHD} of \citeRef{SuppMatEulerApp} for a derivation).

Combining \cref{e:eulerP,e:eulerV} yields a wave equation for the pressure perturbation 
\begin{equation}
    \partial_t^2 \delta P(x,t) - c_s^2 \partial_x^2 \delta P(x,t) = 0 ,
\end{equation}
whose solution for an initially stationary pressure profile, \( \partial_t P(x,0) = 0 \), is given by~\cite{Evans_PartialDifferentialEquations}
\begin{equation}
    \delta P(x,t) 
    = [ \delta P( x - c_s t, 0 ) + \delta P( x + c_s t, 0 ) ] / 2 .
    \label{e:solutionCHDPressure}
\end{equation}
The solution naturally decomposes into a pair of left- and right-moving pressure waves with equal but opposite velocities.
These are the two eigenmodes of CHD that propagate with the speed of sound and are commonly referred to as sound waves~\cite{Landau_FluidMechanics}.

\begin{figure}[tbp]
    \centering
    \includegraphics[width=8.67cm]{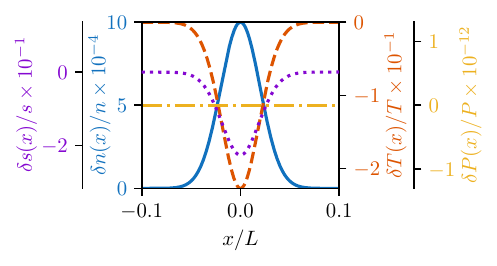}
    \caption{
        Stationary configuration corresponding to the entropy wave of CHD applied to the EoSs of a Lieb-Liniger gas.
        The initial particle number density perturbation is chosen as \( \delta n(x) = 0.001 n \exp[-x^2/(2 \sigma_{\mathrm{ini}}^2)] \), where \( \sigma_{\mathrm{ini}} = 0.02\, L \) denotes the width of the Gaussian density bump.
        The background state is characterized by a density \( n = 2000/L \), low temperature \( \tau = 0.02 \), and weak interaction strength \( \gamma = 0.1 \).
        The pressure is set to be constant, and the resulting temperature profile is obtained by inverting the EoS for pressure \( P \), \cref{e:pressureR1}.
        The corresponding specific entropy profile \( s(x) \) is calculated from \cref{e:entropyR1}.
        Both EoSs are adapted from \citeRef{Kerr_AnalyticThermodynamicProperties}. 
    }
    \label{f:entropyMode}
\end{figure}

In the linearized regime, the pressure waves are completely decoupled from the equation for the specific entropy. \Cref{e:eulerS} corresponds to a non-propagating perturbation of the specific entropy, known as the entropy wave~\cite{Landau_FluidMechanics}, the third eigenmode of the linearized CHD.
Since the sound waves capture all pressure and velocity perturbations, the entropy wave is necessarily stationary, \( \delta v(x,t) = 0 \), and isobaric, \( \delta P(x,t) = 0 \), representing a mechanically equilibrated state.
Conversely, any stationary isobaric perturbation projects exclusively onto the entropy mode.
Since the pressure is generally baroclinic, i.e., depends on both density and temperature, density and temperature perturbations can compensate one another such that the pressure remains constant while the entropy varies spatially.
An example based on the EoSs of a Lieb-Liniger gas is shown in \cref{f:entropyMode}, where the temperature profile was constructed for a prescribed density perturbation by inverting the leading-order expression for the pressure,
\begin{equation}
    P \approx \frac{\hbar^2 n^3}{2m} \left[ \gamma + \frac{\pi}{8} \frac{\tau^2}{\sqrt{\gamma}} \right], 
    \label{e:pressureR1}
\end{equation}
from \citeRef{Kerr_AnalyticThermodynamicProperties}.
The resulting specific entropy fluctuation is obtained from the entropy EoS of \citeRef{Kerr_AnalyticThermodynamicProperties}, rescaled by the total mass \( m N \), yielding
\begin{equation}
    s \approx \frac{\kb}{m} \frac{\pi}{6} \frac{\tau}{\sqrt{\gamma}} .
    \label{e:entropyR1}
\end{equation}
As the existence of the entropy wave relies on the possibility of compensating density perturbations by temperature variations, this wave is also referred to as a heat or thermal wave and is intrinsically a finite-temperature phenomenon.
Physically, the positivity of temperature and density puts a bound on the amplitude of admissible entropy perturbations.
Due to the dissipationless nature of Euler hydrodynamics, global thermal equilibrium is not enforced, and such entropy inhomogeneities persist indefinitely.
Only when dissipative mechanisms such as heat conduction are included, as in Navier-Stokes hydrodynamics~\cite{Navier_MmoireLoisMouvement,Stokes_TheoriesInternalFriction}, do entropy perturbations decay and the system approach global thermal equilibrium~\cite{Boon_MolecularHydrodynamics}.

\section{Absence of entropy waves in generalized hydrodynamics}
\label{s:entropyGHD}

To assess the applicability of CHD to the Lieb-Liniger gas, we need to establish whether the entropy wave of CHD has a counterpart in the excitation spectrum of GHD. For this, we identify the eigenmodes of linearized GHD.
In a flat potential, \( V(x) = \mathrm{const.} \), linearizing \cref{e:ghdTimeEvol} yields
\begin{equation}
    \partial_t \delta\vartheta(\lambda;x,t) + \veff(\lambda) \partial_x \delta\vartheta(\lambda;x,t) = 0 .
\end{equation}
The eigenmodes in GHD are therefore continuously parametrized by the rapidity \( \lambda \).
Their time evolution is given by
\begin{equation}
    \delta\vartheta(\lambda;x,t) = \delta\vartheta(\lambda;x-\veff(\lambda)t,0),
    \label{e:ghdlinearizedTimeEvol}
\end{equation}
showing that each mode undergoes ballistic advection with its corresponding state-dependent effective velocity \( \veff(\lambda) \).

\begin{figure*}[tbp]
    \subfloat[]{\includegraphics[width=8.5cm]{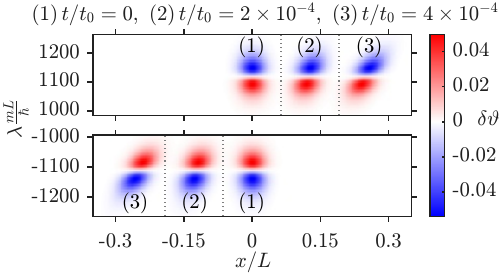}}
    \hspace{0.25cm}
    \subfloat[]{\includegraphics[width=8.5cm]{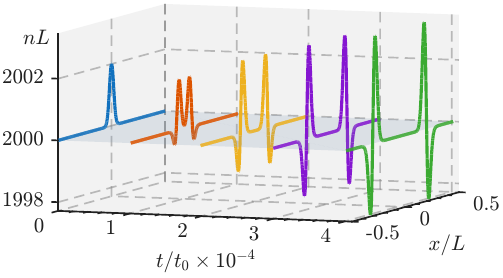}}
    \caption{
        GHD evolution of a CHD entropy wave. 
        The initial condition is similar to the one shown in Fig. \ref{f:entropyMode}, but with the pressure calculated using~\cref{e:ghdCurrent} with \( h_1(\lambda) = m \lambda \) (see \cite{Doyon_NoteGeneralizedHydrodynamics} for details). 
        Panel (a) shows snapshots of the filling-function perturbation \( \delta\vartheta \) as a function of rapidity \( \lambda \) and position \( x \) at times (1) \( t / t_0 = 0 \), (2) \( t / t_0 = 2 \times 10^{-4} \) and (3) \( t / t_0 = 4 \times 10^{-4} \), where \( t_0 = mL^2 / \hbar \).
        The corresponding particle-density evolution is shown in panel (b). 
        Simulations were performed using the iFluid software package of \citeRef{Moller_IntroducingIFluidNumerical}.
        Contrary to the CHD prediction of a stationary state, the initially isobaric configuration does evolve under GHD. 
    }
    \label{f:entropyWave}
\end{figure*}

In the thermal Lieb-Liniger gas, the equation \( \veff(\lambda) = 0 \) has only one solution, \( \lambda = 0 \); in other words, the effective velocity vanishes only at a single rapidity (see \cref{s:suppVEff} of \citeRef{SuppMatEulerApp}).
Since any finite-temperature spatial perturbation leads to a non-singular perturbation of the filling function, such a perturbation excites normal modes with nonzero effective velocity, which propagate ballistically.
Consequently, GHD admits no stationary spatial perturbation analogous to the entropy wave of CHD.
Since any stationary isobaric perturbation projects exclusively onto the entropy wave, CHD cannot faithfully reproduce the dynamics predicted by GHD; 
in fact, the discrepancy between CHD and GHD is already encoded in the initial-state decomposition.

This difference originates in the underlying conservation laws: GHD retains an infinite hierarchy of conserved charges that constrains the full rapidity distribution, whereas CHD conserves only the total particle number, momentum, and energy, thereby allowing fluid cells with different momentum distributions to coexist in mechanical equilibrium.
This distinction is illustrated in \cref{f:entropyWave}, where GHD is initialized with a numerically exact isobaric entropy perturbation, constructed for the same density profile and background temperature as \cref{f:entropyMode}. 
The temperature dip redistributes the local quasiparticle population toward modes with lower effective velocities, while the density bump increases the total quasiparticle density. Although these two changes combine to form a stationary entropy perturbation in CHD, the perturbation evolves immediately in GHD because its rapidity-resolved components propagate at different, generally nonzero effective velocities.

For the weak perturbations considered here, the absence of the entropy wave in GHD suggests a natural measure of the discrepancy between the two theories: the fraction of the initial CHD perturbation contained in the entropy mode, denoted by \( R \).
Since GHD admits no corresponding hydrodynamic mode, this quantity measures the fraction of the dynamics predicted by CHD that has no counterpart in GHD.
Consequently, \( R = 0 \) corresponds to perturbations for which no disagreement is expected on the basis of the entropy wave, while increasing values of \( R \) indicate an increasingly significant mismatch between the two descriptions.
Since stationary isobaric perturbations project exclusively onto the entropy wave, the proposed measure attains its maximum value, \( R = 1 \). 
This correctly signals the inability of CHD to reproduce the corresponding GHD dynamics, as previously discussed.

Since the perturbation is decomposed locally into the eigenmodes of linearized CHD, a spatially varying perturbation gives rise to a position-dependent entropy-wave fraction \( R(x) \), while the mode decomposition itself remains constant in time.
For a general perturbation in particle number density \( \delta n(x) \), velocity \( \delta v(x) \), and temperature \( \delta T(x) \), the local entropy-wave fraction is given by
\begin{equation}
    R(x) =
    \frac{\left(
        \sqrt{1-\frac{c_L}{c_P}} \frac{1}{\sqrt{T \kappa_T}} \frac{\delta n(x)}{n} - \sqrt{\frac{c_L}{c_P}} \sqrt{m n c_L} \frac{\delta T(x)}{T}
    \right)^2}{
        \frac{1}{T \kappa_T} \left( \frac{\delta n(x)}{n} \right)^2 + \frac{m n}{T} (\delta v(x))^2 + m n c_L \left( \frac{\delta T(x)}{T} \right)^2
    },
    \label{e:entropyFraction}
\end{equation}
as derived in \cref{s:appendixEntropyFraction}.
This expression depends on the isothermal compressibility \( \kappa_T = (\partial n / \partial P)_T / n \) and the specific heat capacities at constant length, \( c_L = T (\partial s / \partial T)_{L,N} \), and constant pressure, \( c_P = T (\partial s / \partial T)_{P,N} \).
The thermodynamic identity~\cite{Callen_ThermodynamicsIntroductionThermostatistics}
\begin{equation}
    c_P / c_L = 1 + \frac{ T (\partial P / \partial T)_n^2 }{m n^2 c_L (\partial P / \partial n)_T } \ge 1 
    \label{e:ratioCPCL}
\end{equation}
allows the entropy-wave fraction to be estimated from explicit expressions for pressure \( P(n,T) \) and specific entropy \( s(n,T) \), obtained from the EoSs of \citeRef{Kerr_AnalyticThermodynamicProperties} after rescaling the entropy by total mass \( m N \).

We now examine in detail the experimentally relevant case of an initial pure density perturbation \cite{Schemmer_GeneralizedHydrodynamicsAtom,Malvania_GeneralizedHydrodynamicsStrongly}, \( \delta n \neq 0 \), \( \delta v = 0 \) and \( \delta T = 0 \).
In this case, \cref{e:entropyFraction} simplifies to
\begin{equation}
    R = 1 - \frac{c_L}{c_P} ,
    \label{e:entropyFractionDensityPerturbation}
\end{equation}
where the dependence on \( \delta n(x) \) and hence \( x \) has dropped out.
Consequently, the entropy-wave fraction here is spatially uniform.
Moreover, \( R \) equals the fraction of the initial density perturbation carried by the stationary entropy mode and therefore determines the amplitude of the remaining density bump (see \cref{s:appendixEntropyFraction} for a derivation).

\Cref{e:entropyFractionDensityPerturbation} is consistent with the Landau-Placzek ratio \( R_{LP} = c_P / c_L - 1 \) ~\cite{Landau_StrukturUnverschobenenStreulinie,Boon_MolecularHydrodynamics}, which measures the ratio of the integrated intensity of the central Rayleigh peak to the combined integrated intensities of the two Brillouin side peaks in the light-scattering spectrum of a conventional simple monatomic fluid at equilibrium.
Physically, the connection of our \( R \) with the Landau-Placzek ratio can be understood as follows.
Recall that an initial pure, isothermal density perturbation can be decomposed into the three hydrodynamic eigenmodes: a non-propagating entropy wave and two counter-propagating sound waves.
This decomposition admits an interpretation in terms of the Rayleigh-Brillouin spectrum. 
In that context, the entropy wave appears as the central Rayleigh peak, whereas the two sound modes appear as the Brillouin side peaks.
With this identification, \( R \) may be interpreted as the fraction of the total integrated intensity carried by the Rayleigh peak, while \( 1 - R \) corresponds to the fraction of the total integrated intensity carried by the Brillouin peaks.
The associated ratio of entropy to sound contributions is therefore \( R_{LP} = R / (1 - R) = c_P / c_L - 1 \), which coincides exactly with the Landau-Placzek ratio~\cite{Landau_StrukturUnverschobenenStreulinie,Boon_MolecularHydrodynamics}.

\begin{figure}[tbp]
    \includegraphics[width=8.5cm]{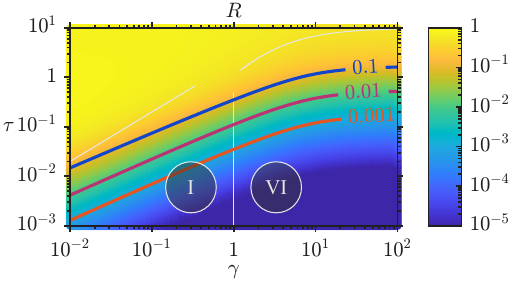}
    \caption{
        Heat map of the entropy-wave fraction, \( R\!=\! 1 \!- \!c_L / c_P \), of an initial pure density perturbation as a function of the dimensionless interaction strength \( \gamma \) and dimensionless temperature \( \tau \) of the Lieb-Liniger gas.
        Contour lines correspond, from top to bottom, to \( R \!=\! \{ 0.1, 0.01, 0.001 \} \).
        The specific heat capacities at constant length \( c_L \) and pressure \( c_P \) were obtained within the GHD framework following the Supplemental Material of \citeRef{Lebek_NavierStokesEquations} (summarized in \cref{s:suppGhdCLCP} in \citeRef{SuppMatEulerApp}), using the iFluid package~\cite{Moller_IntroducingIFluidNumerical}.
        Small values of \( R \) correspond to a negligible discrepancy between CHD and GHD, related to the entropy-wave fraction present in CHD, but absent in GHD. 
        The thin, light-grey lines and labels I and VI follow the nomenclature of different asymptotic regimes of the 1D Bose gas and their crossover boundaries, with regime I corresponding to the weakly interacting gas (\( \gamma\ll 1 \)) in the low-temperature Bogoliubov regime dominated by quantum fluctuations (\( \tau\ll 2\gamma \)), and regime VI corresponding to the strongly interacting gas (\( \gamma \gg 1 \)) in the regime of low-temperature fermionization (\( \tau\ll \pi^2/(1+2/\gamma)^2 \)), where the Tonks-Girardeau regime further corresponds to \( \gamma \to \infty \). Regimes II--V (not shown) correspond to higher temperatures.
    }
    \label{f:entropyExcitation}
\end{figure}

The dependence of the entropy-wave fraction \( R \) on the dimensionless temperature and interaction strength is shown in \cref{f:entropyExcitation} as a heat map. 
The specific heat capacities are evaluated numerically within GHD following the Supplemental Material of \citeRef{Lebek_NavierStokesEquations}; a summary of relevant equations is provided in \cref{s:suppGhdCLCP} of \citeRef{SuppMatEulerApp}.
 We observe that \( R \) decreases with decreasing temperature and increasing interaction strength.
The strongest suppression occurs in the low-temperature, strongly interacting regime.
With the help of contour lines shown in \cref{f:entropyExcitation} at \( R=0.1 \), \( 0.01 \), and \( 0.001 \), we can identify the region of parameter space in which the fraction of the stationary CHD perturbation, albeit spurious, becomes negligible, rendering this source of discrepancy between CHD and GHD inconsequential.

Beyond the numerical results shown in \cref{f:entropyExcitation}, the behavior of \( R \) can be derived analytically following the procedure discussed above.
In the strongly interacting limit, \( \gamma \gg 1 \), and at sufficiently low temperatures, \( T\ll T_F/(1+2/\gamma)^2 \), where \( T_F = \pi^2 T_d \) denotes the Fermi temperature, the rescaled EoSs of \citeRef{Kerr_AnalyticThermodynamicProperties},
\begin{align}
    P \approx& \frac{\hbar^2 n^3}{2m} \left[ \frac{2\pi^2}{3} \left( 1 - \frac{6}{\gamma} \right) + \frac{\tau^2}{6} \left( 1 + \frac{2}{\gamma} \right) \right], 
    \label{e:pressureR6} \\
    c_L \approx& \frac{\kb}{m} \frac{\tau}{6} \left( 1 + \frac{4}{\gamma} \right) ,
    \label{e:specificHeatR6}
\end{align}
together with \cref{e:ratioCPCL} yield, after straightforward algebra, the leading-order result,
\begin{equation}
    R \approx \frac{\tau^2}{3 \pi^2} \left( 1 + \frac{8}{\gamma} \right).
    \label{e:entropyFractionLimitTonks}
\end{equation}
Consequently, in the strongly interacting regime, the entropy-wave contribution is negligibly small, \( R \ll 1 \), at temperatures \( T \ll \sqrt{3}\pi T_d \), implying that CHD agrees reasonably well with GHD up to temperatures that represent a substantial fraction of the quantum degeneracy temperature. 

Following the same steps in the weakly interacting (\( \gamma \ll 1 \)) Bogoliubov regime, dominated by quantum fluctuations, \( \tau \ll 2\gamma \)~\cite{Kerr_AnalyticThermodynamicProperties}, we obtain, from the rescaled EoS of \citeRef{Kerr_AnalyticThermodynamicProperties},
\begin{equation}
    c_L \approx \frac{\kb}{m} \frac{\pi}{6} \frac{\tau}{\sqrt{\gamma}} ,
    \label{e:specificHeatR1}
\end{equation}
together with \cref{e:pressureR1}, the following approximate analytic result,
\begin{equation}
    R \approx \frac{3 \pi}{16} \frac{\tau^2}{\gamma^{3/2}} .
    \label{e:entropyFractionLimitBogoliubov}
\end{equation}
Therefore, in the weakly interacting regime, the parameter-space region in which CHD and GHD are expected to agree according to the small entropy-wave fraction criterion, \( R \ll 1 \), is restricted to \( T \ll 4 \gamma^{3/4} T_d/\sqrt{3\pi} \), which is a progressively narrower temperature window as the interaction strength is reduced.

We observe a common quadratic temperature scaling, \( R \propto T^2 \), in both asymptotic regimes.
In \cref{s:appendixFreeEnergy}, we derive this behavior for arbitrary interaction strengths and determine its interaction-dependent prefactor from the universal low-temperature expansion of the free-energy density~\cite{Panfil_LocalPropertiesRapidity},
\begin{equation}
    R \approx \tau^2 \frac{K^3(\gamma)}{12\pi^2} \left[ \frac{\partial\ln(\gamma^2 K(\gamma))}{\partial\ln(\gamma)} \right]^2 + \mathcal{O}(\tau^4) ,
    \label{e:entropyFractionLuttinger}
\end{equation}
where \( K(\gamma) \) is the Luttinger liquid parameter~\cite{Haldane_EffectiveHarmonicFluid,Cazalilla_BosonizingOnedimensional}.
Here, \( K(\gamma) \) is approximated as~\cite{Ristivojevic_ConjecturesGroundstate,Ristivojevic_ExcitationSpectrumLieb}
\begin{equation}
    K(\gamma) \approx
    \begin{dcases}
        \frac{\pi}{\sqrt{\gamma} \sqrt{1 - \sqrt{\gamma}/(2\pi)} } , & \gamma < 8, \\
        1 + \frac{4}{\gamma} , & \gamma > 8 ,
    \end{dcases} 
    \label{e:luttinger}
\end{equation}
where the crossover value of \( \gamma \simeq 8 \) is chosen to minimize the discrepancy from the numerically exact values of \( K(\gamma) \);
the numerical procedure ~\cite{Korepin_QuantumInverseScattering,Lieb_ExactAnalysisInteracting,Moller_IntroducingIFluidNumerical} used to obtain the exact values and the comparison with the analytic approximations are presented in \cref{s:suppLuttinger} of \citeRef{SuppMatEulerApp}.
As the temperature is reduced, the fraction of a pure density perturbation residing in the CHD-exclusive entropy mode decreases quadratically.
Consequently, the structural discrepancy between CHD and GHD associated with this mode rapidly diminishes and vanishes in the limit \( T \to 0 \), as required by the known equivalence of GHD and CHD in this limit~\cite{Doyon_LargeScaleDescription}.
Accordingly, the dynamics of low-temperature density perturbations are dominated by sound-wave propagation, in agreement with the GHD description.

Although the discussion above focused on pure density perturbations, the general entropy-wave fraction~\eqref{e:entropyFraction} remains equally accessible for other perturbations, such as pure temperature perturbations. 
Within the analytic EoS approach, the remaining thermodynamic quantity entering \cref{e:entropyFraction}, namely the isothermal compressibility \( \kappa_T \), is provided directly by \citeRef{Kerr_AnalyticThermodynamicProperties}.
Likewise, the numerical GHD evaluation can be extended straightforwardly using the corresponding expressions for \( \kappa_T \) from the Supplemental Material of \citeRef{Lebek_NavierStokesEquations} as summarized in \cref{s:suppGhdCLCP} of \citeRef{SuppMatEulerApp}.
Finally, the low-temperature free-energy expansion employed above also determines \( \kappa_T \) through the appropriate thermodynamic derivatives, yielding a representation in terms of the Luttinger liquid parameter analogous to the derivation presented in \cref{s:appendixFreeEnergy}.
Therefore, the methods developed above extend naturally to arbitrary initial perturbations. 
We nevertheless focus on pure density perturbations because of their experimental relevance.

\section{Emergence of sound waves in generalized hydrodynamics}
\label{s:soundGHD}

While the dominance of the two sound waves in the CHD excitation spectrum of pure density perturbations provides an important measure of the validity of CHD as an effective description of the GHD dynamics, it alone does not guarantee agreement with GHD. 
Such agreement additionally requires that the collective dynamics of the infinitely many GHD eigenmodes be captured by the two conventional sound waves of CHD. 
Following the discussion in the previous section, we focus on initial pure density perturbations of thermal equilibrium states. 
In these states, the local filling function at uniform temperature \( T \) takes the Fermi-Dirac-like form~\cite{Yang_ThermodynamicsOneDimensionalSystem}
\begin{equation}
    \vartheta(\lambda;x,t) = \frac{1}{1+\exp(\varepsilon(\lambda;x,t)/k_B T)},
    \label{e:thermalFilling}
\end{equation}
where \( \varepsilon(\lambda;x,t) \) denotes the local pseudoenergy.

To develop some intuition, we first consider the zero-temperature limit.
At \( T = 0 \), 
the system resides in its ground state, where the occupied rapidities form a single Fermi sea bounded by the Fermi rapidities \( \pm \lambda_F \). 
Since low-energy excitations of the ground state arise near the boundaries of the Fermi sea, low-amplitude density perturbations modify the filling function predominantly in the vicinity of the two Fermi edges.
The resulting excitations are therefore localized around \( \pm \lambda_F \) and thus propagate only with the corresponding effective velocities \( \pm v_F \), where \( v_F = \veff(\lambda_F) \).
In this limit, the excitation spectrum of the infinitely many GHD eigenmodes becomes concentrated on two ballistic branches, consistent with the CHD description in terms of left- and right-moving sound waves.
A more detailed discussion of the correspondence between GHD and CHD at \( T = 0 \) is provided in \citeRef{Doyon_LargeScaleDescription} and its Supplemental Material. 
In particular, it is shown that the effective velocity at the Fermi edge coincides with the conventional speed of sound, \( v_F = c_s \).

The correspondence between GHD and CHD relies on the excitation spectrum remaining sufficiently localized in effective velocity, such that the excitations propagate with nearly identical velocities.
At finite temperature, however, thermal fluctuations broaden the sharp Fermi edge, causing the excitation spectrum induced by a density perturbation to extend over a finite range of rapidities and hence of effective velocities~\cite{Doyon_DrudeWeightLieb}. 
According to \cref{e:ghdlinearizedTimeEvol}, these velocity differences cause an initially localized perturbation to broaden ballistically over time, in contrast to the idealized CHD picture in which the left- and right-moving sound waves preserve their shape during propagation.

This observation suggests that the relative spread of effective velocities present in the excitation spectrum of GHD provides a useful measure of the agreement between GHD and CHD. 
To characterize this property, we consider the distribution of effective velocities associated with the excitations, which we refer to as the effective-velocity spectrum. 
To quantify its relative spread, we compare the standard deviation of the effective-velocity spectrum, \( \sigma_v \), to its mean value, \( \mu_v \), and introduce the relative effective-velocity spread as \( \sigmarel = \sigma_v / \mu_v \).
This quantity measures how strongly the effective-velocity spectrum is localized around a common propagation velocity. 
For \( \sigmarel \ll 1 \), the effective-velocity spectrum is narrowly distributed, such that the excitations propagate with nearly the same velocity. 
In this regime, the two sound-wave excitations of CHD provide a good approximation to the underlying GHD excitation spectrum, and deviations between the predictions of CHD and GHD accumulate only on long timescales.
In contrast, \( \sigmarel \sim 1 \) indicates that the spread of effective velocities is comparable to the mean propagation velocity itself. 
Consequently, deviations between the predictions of CHD and GHD are expected to emerge on timescales comparable to those of advective transport.

To evaluate this measure, we first determine how the initial pure density perturbation modifies the filling function.
Since the filling function completely characterizes the local GHD state, it determines the corresponding perturbations of all hydrodynamic observables.
In particular, it also determines the resulting effective-velocity spectrum from which the relative effective-velocity spread is obtained.
Because the filling function depends on the pseudoenergy through the Fermi-Dirac-like relation~\eqref{e:thermalFilling}, its perturbation is obtained from the corresponding perturbation of the pseudoenergy, which is determined by the initial state.
To generate a pure density perturbation, we introduce a spatial variation of the chemical potential \( \delta\mu(x) \) at uniform temperature. 
The resulting perturbation of the pseudoenergy is given by the identity,
\begin{equation}
    \delta\varepsilon(\lambda;x,t=0) = - \frac{2\pi\hbar}{m} f(\lambda) \delta\mu(x) 
    \label{e:deltaMu}
\end{equation}
(see \cref{s:suppGHD} in \citeRef{SuppMatEulerApp}).
The resulting perturbation of the filling function follows from linearizing the Fermi-Dirac-like distribution~\eqref{e:thermalFilling} with respect to the pseudoenergy perturbation \( \delta\varepsilon \) around the uniform background state, 
\begin{math}
    \delta\vartheta(\lambda;x,t) = ( \partial\vartheta / \partial\varepsilon )|_{\mathrm{bg}}\, \delta\varepsilon(\lambda;x,t)
\end{math},
where the derivative is evaluated at the uniform thermal background state and is therefore independent of both space and time:
\begin{subequations}
\begin{align}
    \left. \frac{\partial\vartheta(\lambda;x,t)}{\partial\varepsilon(\lambda;x,t)} \right|_{\mathrm{bg}}
    =& - \frac{1}{\kb T} \frac{1}{4\cosh^2(\varepsilon(\lambda) / 2 \kb T)} \label{e:deltaFilling_Fermi} \\
    =& - \frac{1}{\kb T} \vartheta(\lambda) [ 1 - \vartheta(\lambda) ] \label{e:deltaFilling_filling}.
\end{align} 
\label{e:deltaFilling}
\end{subequations}

Combining \cref{e:deltaFilling_filling,e:deltaMu}, we obtain the perturbation of the filling function
\begin{equation}
    \delta\vartheta(\lambda;x,t=0) = \frac{2 \pi \hbar}{m} \vartheta(\lambda) [ 1 - \vartheta(\lambda) ] f(\lambda) \frac{\delta\mu(x)}{\kb T} .
    \label{e:perturbationFilling}
\end{equation}

The response kernel of the filling function~\eqref{e:deltaFilling} is maximal at half filling, \( \vartheta(\lambda_{\mathrm{crit}}) = 0.5 \), corresponding to \( \varepsilon(\lambda_{\mathrm{crit}}) = 0 \).
As a function of the pseudoenergy, the response kernel has the full width at half maximum
\begin{math}
    \Delta\varepsilon = 4\arcosh(\sqrt{2}) \kb T .
\end{math}
This width defines the characteristic pseudoenergy interval over which the response kernel has appreciable magnitude.
Consequently, it provides a direct indication of how localized the filling-function perturbation remains around the Fermi edge, which in turn determines the localization of the effective-velocity spectrum. 
In the Tonks-Girardeau limit~\cite{Tonks_CompleteEquationState,Girardeau_RelationshipSystemsImpenetrable}, 
the response kernel reduces to the familiar thermal broadening of the Fermi edge of a free Fermi gas.
This correspondence follows from the exact mapping of the infinitely strongly interacting Lieb-Liniger gas onto a free Fermi gas~\cite{Girardeau_RelationshipSystemsImpenetrable} (see \cref{s:suppTonks} in \citeRef{SuppMatEulerApp}).

We next exploit the symmetry of the thermal background state to separate the excitation spectrum into negative- and positive-velocity branches corresponding to left- and right-moving excitations.
For thermal equilibrium states, the quasiparticle energy \( e_{\mathrm{LL}} = - \mu + m \lambda^2 / 2 \) is symmetric in rapidity. 
Consequently, the pseudoenergy, filling function, density of states, and, as a result, the filling-function perturbation~\eqref{e:perturbationFilling} are also symmetric, whereas the effective velocity is antisymmetric as discussed in \cref{s:suppSymmetries} of \citeRef{SuppMatEulerApp}.
Moreover, the effective velocity has the same sign as the rapidity, as shown in \cref{s:suppVEff} of \citeRef{SuppMatEulerApp}. 
Consequently, density perturbations excite contributions with negative and positive effective velocities in a symmetric manner, naturally splitting the dynamics into negative- and positive-velocity branches.
The CHD excitation spectrum likewise consists of symmetric left- and right-moving sound waves, as shown in \cref{e:solutionCHDPressure}.
It is therefore natural to associate the negative- (positive-) velocity branch of GHD with the left- (right-) moving sound wave of CHD and compare their properties separately.
By symmetry, it is sufficient to restrict the following analysis to the positive-velocity branch and compare it with the corresponding right-moving sound wave.

To characterize the propagation of the right-moving branch, we determine its mean propagation velocity and ballistic broadening.
According to the linearized GHD evolution~\eqref{e:ghdlinearizedTimeEvol}, each normal mode propagates ballistically with its effective velocity.
The initial filling-function perturbation~\eqref{e:perturbationFilling} therefore evolves as
\begin{equation}
    \delta\vartheta(\lambda;x,t) = \frac{2 \pi \hbar}{m \kb T} \vartheta(\lambda) [1-\vartheta(\lambda)] f(\lambda) \delta\mu( x - \veff(\lambda) t ) .
    \label{e:fillingEvolution}
\end{equation}
As the filling function evolves in time, the conserved charges~\eqref{e:ghdCharges} evolve accordingly;
in particular the particle number density corresponding to the single-particle eigenvalue \( h(\lambda) = 1 \).
Besides being a commonly measured observable, it is also the quantity directly perturbed by the initial perturbation considered here.
Linearizing the particle number density with respect to the filling-function perturbation and restricting the rapidity integral to positive effective velocities yields the right-moving contribution
\begin{equation}
    \delta n_+(x,t) = \frac{\hbar}{m} \intd{(2\pi \lambda)}{0}{\infty} f^2(\lambda) \delta\vartheta(\lambda;x,t) .
    \label{e:N}
\end{equation}
For the derivation, for arbitrary charge and current densities, see \cref{s:suppLinearisedChargeGHD} in \citeRef{SuppMatEulerApp}.
Since the overall perturbation amplitude does not affect its propagation velocity or broadening within linearized hydrodynamics, we normalize \( \delta n_+(x,t) \) by its total particle number perturbation.
The normalized density perturbation \( \delta \tilde n_+(x,t) \) therefore characterizes the spatial distribution of the perturbation.
Combining \cref{e:fillingEvolution,e:N} then yields
\begin{equation}
    \delta\tilde n_+(x,t) = \intd{\lambda}{0}{\infty} p(\lambda) \delta\tilde\mu( x - \veff(\lambda) t ) ,
    \label{e:densityEvolution}
\end{equation}
where
\begin{equation}
    \delta\tilde\mu(x) = \frac{\delta\mu(x)} {\intd{x'}{-\infty}{\infty} \delta\mu(x')}
\end{equation}
denotes the normalized initial chemical potential perturbation profile and
\begin{equation}
    p(\lambda) = \frac{ f_p(\lambda) f_h(\lambda) f(\lambda) }{ \intd{\lambda'}{0}{\infty} f_p(\lambda') f_h(\lambda') f(\lambda') }
    \label{e:vEffWeight}
\end{equation}
defines a normalized weight distribution over rapidities.
\Cref{e:densityEvolution} provides a direct physical interpretation of \( p(\lambda) \).
The initial perturbation excites normal modes labelled by their rapidities, and each mode transports its contribution ballistically with velocity \( \veff(\lambda) \).
The weight \( p(\lambda) \) quantifies the relative contribution of the different rapidities to the propagation of the density perturbation.
Accordingly, \( p(\lambda) \) defines the effective-velocity spectrum associated with the particle number density response to the chemical-potential perturbation.

With the effective-velocity spectrum established, we now turn to its dynamical consequences for the normalized perturbation.
The center of the perturbation is readily evaluated from \cref{e:densityEvolution} as
\begin{equation} 
    \mu_x(t) = \intd{x}{-\infty}{\infty} x\,\delta\tilde n_+(x,t) = \mu_x(0) + \mu_v t , 
\end{equation} 
where 
\begin{equation}
    \mu_v = \intd{\lambda}{0}{\infty} \veff(\lambda) p(\lambda) .
    \label{e:vEffExpected}
\end{equation}
The center of \( \delta\tilde n_+(x,t) \) therefore propagates linearly in time with velocity \( \mu_v \), corresponding to the mean value of the effective-velocity spectrum.
\( \mu_v \) therefore provides the characteristic propagation velocity and sets the relevant velocity scale of the density dynamics.

The spectrum generally contains a finite range of effective velocities around \( \mu_v \).
As these contributions separate ballistically according to \cref{e:densityEvolution}, the particle number density perturbation broadens over time.
To quantify this effect, we evaluate the spatial variance of the perturbation, obtaining
\begin{equation}
    \sigma_x^2(t)
    = \intd{x}{-\infty}{\infty} [ x - \mu_x(t) ]^2 \delta\tilde n_+(x,t)
    = \sigma_x^2(0) + ( \sigma_v t )^2 ,
    \label{e:densityBroadening}
\end{equation}
where
\begin{equation}
    \sigma_v^2 = \intd{\lambda}{0}{\infty} [ \veff(\lambda) - \mu_v ]^2 p(\lambda) .
    \label{e:vEffStd}
\end{equation}
The variance of the effective-velocity spectrum therefore directly determines the ballistic broadening rate of the density perturbation.

With this established, \cref{e:vEffExpected,e:vEffStd} naturally yield the relative effective-velocity spread \( \sigmarel = \sigma_v / \mu_v \).
As motivated above, this quantity compares precisely the rate at which the density perturbation broadens with the rate at which it propagates.
Notably, within the linear-response treatment of an initial chemical-potential perturbation \( \delta\mu(x) \), all dependence on the amplitude and spatial profile of \( \delta\mu(x) \), or equivalently the density perturbation, drops out.
Consequently, the effective-velocity spectrum, and thus the tendency of the induced perturbation to broaden ballistically, is fully determined by the thermodynamic background state alone.

\begin{figure}[tbp]
    \centering
    \includegraphics[width=8.5cm]{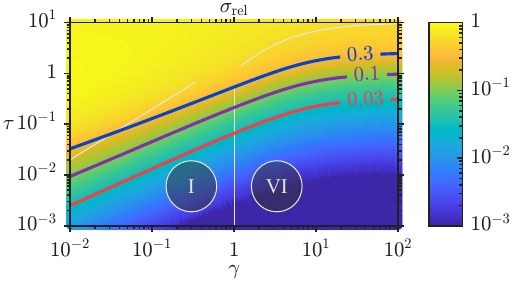}
    \caption{
        Heat map of the relative effective-velocity spread \( \sigmarel \) of the effective-velocity spectrum associated with an initial pure density perturbation in the Lieb-Liniger gas as a function of dimensionless interaction strength \( \gamma \) and dimensionless temperature \( \tau \).
        Contour lines correspond, from top to bottom, to \( \sigmarel = \{ 0.3,\ 0.1,\ 0.03 \} \).
        Values were obtained by numerically evaluating \cref{e:vEffExpected,e:vEffStd} using the iFluid package \cite{Moller_IntroducingIFluidNumerical}.
        Small values of \( \sigmarel \) indicate a narrow effective-velocity spectrum and therefore a regime in which the continuous GHD excitation spectrum is faithfully represented by the two sound-wave modes of CHD. 
        The thin, light-grey lines and labels I and VI follow the nomenclature described in the caption to \cref{f:entropyExcitation}.
    }
    \label{f:spreadvEff}
\end{figure}

We now evaluate \( \sigmarel \) over the Lieb-Liniger parameter space by numerically computing \cref{e:vEffExpected,e:vEffStd} for a range of dimensionless interaction strengths \( \gamma \) and dimensionless temperatures \( \tau \). 
The resulting heat map is shown in \cref{f:spreadvEff}.
The relative effective-velocity spread remains small in the regime of low temperatures and strong interactions, shown predominantly in shades of blue. 
In this region, the effective-velocity spectrum is strongly localized around its mean propagation velocity, indicating that most excitations propagate with nearly the same effective velocity. 
Consequently, the excitation spectrum of the infinitely many GHD eigenmodes is well approximated by the two conventional sound waves of CHD.
In contrast, the relative effective-velocity spread increases with increasing temperature and decreasing interaction strength.
This increase reflects a broadening of the effective-velocity spectrum such that the perturbation samples a wider range of propagation velocities. 
As a result, ballistic broadening becomes increasingly relevant and the ability of the two sound-wave excitations of CHD to approximate the continuous GHD excitation spectrum is expected to deteriorate.
For a chosen threshold value of \( \sigmarel \), the corresponding contour line in \cref{f:spreadvEff} separates regions in which the effective-velocity spectrum remains sufficiently localized from those in which the spread of propagation velocities becomes significant. 
This provides a quantitative criterion for identifying the parameter regimes in which a close correspondence between GHD and the two-sound-wave description of CHD is expected.

While \cref{f:spreadvEff} provides a quantitative overview of the full parameter space, the low-temperature regime admits an analytical treatment that reveals how the relative effective-velocity spread approaches the CHD limit. 
In particular, this treatment yields the asymptotic dependence of \( \sigmarel \) on temperature and interaction strength and provides a simple closed-form approximation that avoids numerical evaluation within the full GHD framework. 
In this regime, the response to the perturbation is strongly localized in rapidity around \( \lambda_{\mathrm{crit}} \).
Consequently, the dominant contribution to the integrals defining the mean propagation velocity and velocity variance originates from a narrow rapidity interval around \( \lambda_{\mathrm{crit}} \).
This localization permits a systematic low-temperature expansion of the quantities entering \cref{e:vEffExpected,e:vEffStd}.
Retaining only the leading-order temperature dependence yields 
\begin{equation}
    \sigmarel \approx \frac{\tau}{4\pi\sqrt{3}} \sqrt{K^3(\gamma)} \frac{\partial\ln(\gamma^2 K(\gamma))}{\partial\ln(\gamma)} + \mathcal{O}(\tau^3) ,
    \label{e:ghdLuttinger}
\end{equation}
where \( K(\gamma) \) denotes the Luttinger liquid parameter.
The derivation is presented in \cref{s:appendixSigmaRel}.

The above linear temperature dependence implies that the relative effective-velocity spread vanishes in the limit \( T \to 0 \), 
corresponding to the collapse of the effective-velocity spectrum onto the two sound-wave branches of CHD and the resulting reduction of GHD to CHD, as discussed at the beginning of this section.

While the temperature dependence is universally linear, the interaction-dependent factor determines the rate at which the relative effective-velocity spread increases with temperature. 
Equivalently, for a fixed threshold value of \( \sigmarel \), the inverse interaction-dependent factor sets the characteristic temperature scale at which velocity broadening becomes relevant and therefore the ability of CHD to accurately describe the GHD dynamics deteriorates.

In the weakly interacting regime, inserting the approximation~\eqref{e:luttinger} for the Luttinger liquid parameter into \cref{e:ghdLuttinger} yields
\begin{equation}
    \sigmarel \approx \frac{\sqrt{3\pi}}{8} \frac{\tau}{\gamma^{3/4}} .
    \label{e:ghdBogoliubov}
\end{equation}
For a fixed threshold value of \( \sigmarel \), the characteristic temperature at which velocity broadening becomes relevant increases proportionally to \( \gamma^{3/4} \) as the interaction strength is increased.
The largest attainable temperature scale is reached in the Tonks-Girardeau limit, \( \gamma \to \infty \).
In this limit, the strong-interaction approximation~\eqref{e:luttinger} yields
\begin{equation}
    \sigmarel \approx \frac{\tau}{2\sqrt{3}\pi} \left[ 1 + \frac{4}{\gamma} \right] .
    \label{e:ghdTonks}
\end{equation}
This behavior is consistent with the contour lines of \cref{f:spreadvEff}, which initially shift towards higher temperatures with increasing interaction strength before saturating as the Tonks-Girardeau limit is approached.
(A further quantitative comparison of these analytic approximations and numerical results is discussed in the next section.)

Having identified \( \mu_v \) and \( \sigma_v \) as the propagation velocity and ballistic broadening rate of the particle number density perturbation, the relative effective-velocity spread admits a simple timescale interpretation.
A natural timescale for the propagation dynamics is the advective timescale \( t_{\mathrm{adv}} = \ell / \mu_v \), which characterizes the time required for the perturbation to propagate over a distance comparable to its initial width~\( \ell \).
During this time, excitations with different effective velocities separate by a distance \( \Delta x = \sigma_v t_{\mathrm{adv}} = \sigmarel \ell \), with the standard deviation \( \sigma_v \) providing the typical difference in propagation velocities within the excitation spectrum.
Consequently, broadening becomes comparable to the initial width, \( \sigma_v t_{\mathrm{dis}} \simeq \ell \), 
after a characteristic dispersive timescale \( t_{\mathrm{dis}} = t_{\mathrm{adv}} / \sigmarel \).
Indeed, the width of the perturbation, \cref{e:densityBroadening}, evolves as
\begin{equation}
    \sigma_{x}(t) = \sqrt{\ell^2 + (\sigma_v t)^2} = \ell \sqrt{1 + (t / t_{\mathrm{dis}})^2} ,
    \label{e:densityBroadeningRescale}
\end{equation}
identifying \( t_{\mathrm{dis}} \) as the characteristic timescale for ballistic broadening.
The inverse relative effective-velocity spread \( 1 / \sigmarel = t_{\mathrm{dis}} / t_{\mathrm{adv}} \) therefore measures the separation between the timescales of ballistic broadening and advective transport.
For \( \sigmarel \ll 1 \), broadening develops only on times much longer than the characteristic propagation time across the perturbation, such that the dynamics is dominated by advection and remains well described by CHD.
In contrast, \( \sigmarel \sim 1 \) implies that broadening and transport occur on comparable timescales, signaling the breakdown of an effective description in terms of CHD sound waves.

\section{Comparison of measures of applicability of CHD}
\label{s:comparison}

We have identified two complementary measures of the applicability of CHD. 
The entropy-wave fraction \( R \) quantifies the fraction of the initial CHD perturbation carried by the entropy mode that has no counterpart in GHD.
By contrast, the relative standard deviation \( \sigmarel \) quantifies the spread of effective velocities within the GHD excitation spectrum and therefore provides a measure of how accurately the infinitely many rapidity-resolved excitation modes can be approximated by the sound-wave sector of CHD.
Therefore, a reliable CHD approximation requires both \( R \ll 1 \) and \( \sigmarel \ll 1 \).

The relative standard deviation directly probes the GHD excitation spectrum.
However, its evaluation requires the full rapidity-resolved quasiparticle description and hence the machinery of the thermodynamic Bethe ansatz and GHD.
Furthermore, the analysis presented in \cref{s:soundGHD} applies specifically to the evolution of a density perturbation.
In contrast, the entropy-wave fraction depends only on equilibrium quantities, admits simple low-temperature, closed-form analytic expressions, and remains applicable to arbitrary CHD initial conditions.
It therefore provides a practical and readily computable measure of the applicability of CHD.
If higher accuracy in \( R \) is required, systematic improvements can be achieved by including higher-order terms in the underlying low-temperature expansions.
Importantly, \( R \) is not merely a proxy for \( \sigmarel \).
Whenever \( R \) is not small, a significant fraction of the dynamics predicted by CHD has no counterpart in GHD.
In this case, CHD cannot provide a quantitatively reliable approximation, rendering an evaluation of \( \sigmarel \) unnecessary.

While both measures ultimately originate from the same structural difference between CHD and GHD, namely the replacement of the infinitely many ballistic excitation modes of integrable hydrodynamics by only three conserved hydrodynamic modes, they quantify different consequences of this reduction.
There is no obvious reason to expect a simple relation between their dependence on interaction strength and temperature.
However, a comparison of the low-temperature approximations, \cref{e:ghdLuttinger,e:entropyFractionLuttinger}, reveals the relation 
\begin{equation}
    \sigmarel = \sqrt{R} / 2 + \mathcal{O}(\tau^3) ,
\label{e:relationMeasures}
\end{equation}
at fixed \( \gamma \), which is remarkable.

\begin{figure}[tbp]
    \includegraphics[width=8.5cm]{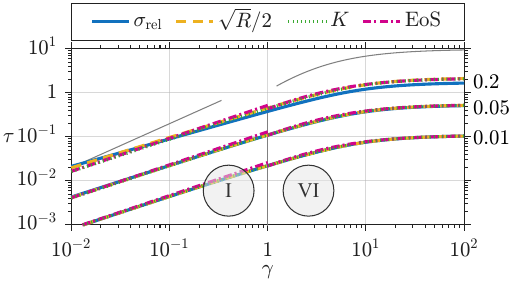}
    \caption{
        Comparison between the entropy-wave fraction, \( R \), relative velocity dispersion, \( \sigmarel \), and their analytic approximations for initial pure density perturbations in the Lieb-Liniger model.
        The contour lines of the rescaled entropy-wave fraction \( \sqrt{R} / 2 \) and \( \sigmarel \) are shown in the parameter space spanned by the dimensionless interaction strength \( \gamma \) and dimensionless temperature \( \tau \), using the data shown in \cref{f:spreadvEff,f:entropyExcitation}. 
        The displayed leading-order analytic approximations are \cref{e:ghdLuttinger,e:luttinger}, labeled \( K \), as well as \cref{e:ghdBogoliubov} for \( \gamma < 1 \) and \cref{e:ghdTonks} for \( \gamma > 1 \), collectively labeled EoS. 
        The paired contour levels correspond, from top to bottom, to \( \sigmarel = \{ 0.2, 0.05, 0.01 \} \). 
        All displayed contours closely track each other throughout the low-temperature \( \tau \) regime, whereas small deviations emerge as the temperature is increased. 
        The thin, light-grey lines and labels I and VI follow the nomenclature described in the caption to Fig.~\ref{f:entropyExcitation}.
    }
    \label{f:comparisonMeasures}
\end{figure}

The validity of this relation is examined in \cref{f:comparisonMeasures}.
Throughout the low-temperature regime, the contour lines obtained from the numerical evaluation of both sides of \cref{e:relationMeasures} closely follow one another.
Moreover, each analytical approximation accurately reproduces the corresponding numerical result within its domain of validity.
Together, these results demonstrate that \cref{e:entropyFractionDensityPerturbation} can be used to accurately evaluate the relative spread of effective velocities from the specific heat capacities according to
\begin{equation}
    \sigmarel = \frac{1}{2} \sqrt{ 1 - \frac{c_L}{c_P} } .
\end{equation}
throughout the low-temperature regime.

As \( \sigmarel \) increases with temperature, its magnitude provides a practical indicator of the onset of finite-temperature effects and therefore of the extent of the low-temperature regime at a given interaction strength, where CHD can serve as a good approximation to GHD.
As can be seen from \cref{f:comparisonMeasures}, noticeable deviations emerge as \( \sigmarel \) increases and reaches values of order unity. 
For \( \sigmarel \sim 1 \), higher-order thermal corrections are no longer negligible and the leading-order low-temperature approximation is no longer sufficient.
Likewise, the low-temperature approximation of \( R \) deteriorates once \( R \) becomes of order unity. 
The numerical relation between \( \sigmarel \) and \( R \) also begins to deviate at the same \( \mathcal{O}(1) \) scale. 
This observation suggests that, while both distinct observables are governed by the same leading-order low-temperature expressions, their higher-order thermal corrections may differ.

Having obtained analytical expressions for both complementary measures of discrepancy between CHD and GHD, we propose a framework for assessing the applicability of CHD. 
By specifying an acceptable tolerance for each measure, one can determine, for any interaction strength, the temperature range over which CHD provides a sufficiently accurate description. 
The tolerances can be chosen independently, reflecting the distinct physical aspects of the CHD-GHD deviation captured by the two criteria. 
To validate this framework, we applied GHD and CHD independently to a sample of parameter sets satisfying the corresponding tolerance criteria. 
In all cases considered, the CHD and GHD predictions for the time evolution of the particle number density distribution were found to be in close agreement with each other.

\begin{figure*}[tbp]
    \centering
    \subfloat[\label{f:compareGhdChd_snapshot}]{\includegraphics[width=8.5cm]{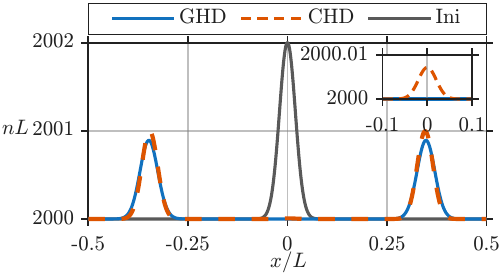}}
    \hspace{0.25cm}
    \subfloat[\label{f:compareGhdChd_width}]{\includegraphics[width=8.5cm]{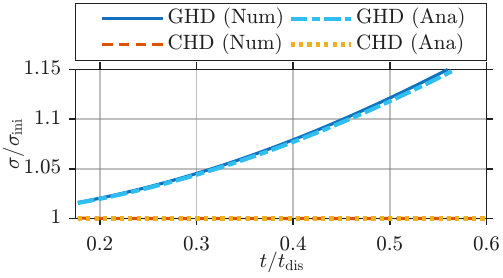}}
    \caption{
        Comparison of GHD and CHD predictions for the evolution of an initial particle number density perturbation (grey solid line) in a cold (\( \tau = 0.3 \)), strongly interacting (\( \gamma = 50 \)) Lieb-Liniger gas with density \( n = 2000 / L \).
        Panel (a) shows the numerically obtained density profile at \( t_{\mathrm{snap}} \approx 0.52\, t_{\mathrm{dis}} \) for GHD (blue solid line) and CHD (orange dashed line), where \( t_{\mathrm{dis}} \approx 1.6 \times 10^{-4}\, m L^2 / \hbar \) is the characteristic dispersive timescale, \cref{e:dispTimeScale}.
        Panel (b) shows the corresponding (numerically extracted) standard deviations \( \sigma \) of the left- and right-moving density perturbations after they have spatially separated.
        Additionally, we show the corresponding analytical predictions: a constant perturbation width for CHD (yellow dotted line) and ballistic broadening for GHD (light-blue dash-dotted line) according to \cref{e:densityBroadeningRescale}. 
        The initial density perturbation is a Gaussian density bump, \( \delta n(x) = 0.001 n \exp[-x^2/(2 \sigma_{\mathrm{ini}}^2)]) \), with width \( \sigma_{\mathrm{ini}} = 0.02\, L \).
        CHD was simulated in XMDS2~\cite{Dennis_XMDS2FastScalable} using \cref{e:eulerN} together with \cref{e:eulerVAppendix,e:eulerTAppendix} from \cref{s:appendixHydrodynamicEq}.
        The necessary analytic EoSs \eqref{e:pressureR6} and \eqref{e:specificHeatR6} were taken from \citeRef{Kerr_AnalyticThermodynamicProperties}. 
        GHD simulations were performed using the iFluid package~\cite{Moller_IntroducingIFluidNumerical}.
    }
    \label{f:compareGhdChd}
\end{figure*}

We illustrate the proposed framework for a cold (\( \tau = 0.3 \)), strongly interacting (\( \gamma = 50 \)) Lieb-Liniger gas of density \( n = 2000 / L \).
The strong-interaction approximation~\eqref{e:entropyFractionLimitTonks} predicts a small entropy-wave fraction of \( R \approx 0.0035 \ll 1 \), implying that the stationary density bump carried by the CHD-exclusive entropy mode retains only approximately \( 0.35 \% \) of the initial density-perturbation amplitude.
Consistent with this prediction, the numerically extracted amplitude of the stationary density perturbation in the CHD simulation is approximately \( 0.36 \% \) of the initial perturbation amplitude.
\Cref{f:compareGhdChd_snapshot} shows a snapshot of the density profile after the propagating perturbations have spatially separated; at this scale, the stationary density perturbation is too small to be visually resolved, however it can be seen in the inset which zooms in. 
In contrast, GHD predicts the complete absence of a stationary density mode, and no stationary density perturbation is observed in the corresponding simulation. 
Consequently, no visually discernible difference remains between the CHD and GHD density profiles in the vicinity of the initial perturbation, indicating that nearly the entire density perturbation is carried by the propagating sound waves.

However, the sound-wave sector reveals a departure of CHD from GHD.
As shown in \cref{f:compareGhdChd_snapshot}, the GHD sound waves appear slightly broader than the CHD sound waves.
To quantify this difference, we extract the widths of the left- and right-moving density perturbations after their spatial separation; the resulting time evolution is shown in \cref{f:compareGhdChd_width}.
As Euler-scale CHD is nondispersive, the width of the density perturbation remains constant throughout the evolution, in excellent agreement with the numerical CHD results.
In contrast, the strong-interaction approximation, \cref{e:ghdTonks}, predicts a finite relative effective-velocity spread, \( \sigmarel \approx 0.030 \ll 1 \), corresponding to a characteristic dispersive timescale \( t_{\mathrm{dis}} \approx 34\, t_{\mathrm{adv}} \) as discussed in \cref{s:soundGHD}.
To compare the observed broadening dynamics in \cref{f:compareGhdChd_width} with this prediction, the simulation time is expressed in units of \( t_{\mathrm{dis}} \). 
The advective timescale \( t_{\mathrm{adv}} \) is taken as the time required for the perturbation to propagate across the width of the initial Gaussian profile \( \ell = 0.02\,L \).
The mean propagation velocity \( \mu_v \) is estimated by the speed of sound \( c_s \),
\begin{equation}
    c_s^2 = \frac{1}{m} \left( \frac{\partial P}{\partial n} \right)_T + \frac{T}{m^2 n^2 c_L} \left( \frac{\partial P}{\partial T} \right)_{n}^2 ,
\end{equation}
(see \cref{s:suppSpeedOfSound} in \citeRef{SuppMatEulerApp}).
Using the analytic EoSs~\eqref{e:pressureR6} and~\eqref{e:specificHeatR6}, we obtain a value that agrees with the numerically determined mean propagation velocity from \cref{e:vEffExpected} to two significant figures.
Consistently, the CHD and GHD sound-wave packets occupy nearly identical positions in \cref{f:compareGhdChd_snapshot}.
We thus predict the characteristic dispersive timescale 
\begin{equation}
    t_{\mathrm{dis}} = \frac{1}{\sigmarel} \frac{\ell}{\mu_v} \approx 1.6 \times 10^{-4}\, m L^2 / \hbar .
    \label{e:dispTimeScale}
\end{equation}
The broadening predicted by \cref{e:densityBroadeningRescale} accurately reproduces the numerical GHD results.
The discrepancy arises from the finite-order truncation of the underlying EoSs and can be systematically reduced by including higher-order corrections.
We conclude that the observed deviations occur precisely in the form predicted by the measures \( R \) and \( \sigmarel \): the stationary entropy-wave amplitude and the broadening of the propagating density perturbations are both quantitatively reproduced.

\section{Conclusion}

We investigated the relation between CHD and GHD in the finite-temperature Lieb-Liniger gas.
A comparison of pure density and isobaric entropy perturbations shows that the correspondence between CHD and GHD cannot be characterized solely by temperature and interaction strength.
Instead, the extent to which GHD can be approximated by CHD depends crucially on the hydrodynamic modes excited by the initial perturbation. 
These findings complement earlier nonlinear double-well release experiments~\cite{Schemmer_GeneralizedHydrodynamicsAtom}, which demonstrated CHD--GHD discrepancies associated with the development of locally nonthermal rapidity distributions.
Our analysis isolates and quantifies limitations of CHD already within linear response, without requiring nonlinear shock formation.

Specifically, a comparison of the linearized excitation spectra around a thermal state of the two theories reveals that the stationary entropy wave present in CHD has no counterpart in GHD.
We quantified this discrepancy through the entropy-wave fraction \( R \), which measures the fraction of an initial CHD perturbation that is spuriously predicted to remain stationary within the CHD description.
Importantly, \( R \) can be computed directly from equilibrium quantities and remains applicable to arbitrary initial CHD perturbations.
Whether CHD provides a sufficiently accurate description then depends on the tolerance that one wishes to adopt.

We concentrated in more detail on experimentally relevant density perturbations.
Although linearized GHD possesses a continuous spectrum of rapidity-resolved excitation modes, we showed that density perturbations excite only a narrow portion of this spectrum at low temperatures.
As a result, the dynamics are well approximated by the two sound waves of linearized CHD.
The validity of this approximation is limited by the finite spread of effective velocities \( \sigmarel \), which eventually induces deviations from CHD past the characteristic dispersion timescale, \( t_{\mathrm{adv}}/\sigmarel \), where \( t_{\mathrm{adv}} \) is the characteristic advection timescale.

Importantly, readily computable leading-order expressions for \( \sigmarel \) at low temperatures allow this timescale to be estimated directly.
Together with corresponding analytical expressions for the complementary entropy-wave fraction \( R \), they provide a practical framework for assessing the validity of CHD.
In the zero-temperature limit, both measures vanish, reflecting the recovery of CHD from GHD.
Specifically, \( \sigmarel \) vanishes linearly with temperature, whereas \( R \) vanishes quadratically.
For a weak, initially isothermal density perturbation, we find \( \sigmarel \simeq \sqrt{R}/2 \) to leading order at low temperature, so the velocity spread can be estimated from the equilibrium heat capacities.
Strong interactions suppress finite-temperature effects sufficiently for CHD to remain quantitatively accurate up to temperatures that constitute a significant fraction of the quantum degeneracy scale. 
In contrast, weakly interacting gases require a full GHD description already at comparatively lower temperatures.

The ability to distinguish between these regimes is valuable not only because CHD offers an analytically and computationally simpler description, but also because it determines whether observations admit an interpretation in terms of a small number of hydrodynamic modes. 
Departures from this regime, on the other hand, signal genuinely GHD behavior associated with the underlying continuum of rapidity-resolved excitations.

More broadly, our results illustrate how simple hydrodynamic behavior can emerge from a fundamentally richer integrable description.
Owing to its analytical tractability and experimental realizability, the Lieb-Liniger model offers a unique opportunity to investigate this emergence quantitatively and to directly compare theoretical predictions with experimental observations.

\begin{acknowledgments}

C.D. acknowledges T.G. Hiranandani\orcidlink{0009-0000-3506-5224} for valuable discussions.
C.D. further acknowledges support from The University of Queensland Graduate Research School Scholarship (UQGRSS) and an Australian Government Research Training Program (RTP) Scholarship.
K.V.K. acknowledges funding from the Australian Research Council Discovery Project Grant No. DP240101033. 
Computational resources were provided by The University of Queensland (UQ) through the Friday supercomputer.
The authors used Microsoft Copilot Chat provided through UQ's Microsoft 365 license to improve the clarity, grammar, and readability of the manuscript. 
All scientific content, analysis, interpretations, and conclusions were developed and verified by the authors, and they remain fully responsible for the manuscript.

\end{acknowledgments}

\appendix
\crefalias{section}{appendix}

\section{Eigenmode decomposition of CHD}
\label{s:appendixEntropyFraction}

In this appendix, we derive the entropy-wave fraction defined in \cref{e:entropyFraction} by decomposing an initial perturbation into the three eigenmodes of linearized CHD.

Linearizing the hydrodynamic equations for particle number density \( n(x,t) \), \cref{e:eulerN}, particle current density \( j(x,t) \), \cref{e:eulerJ}, and energy density \( e(x,t) \), \cref{e:eulerE}, around the homogeneous co-moving thermal background state, i.e., 
\begin{align}
    n(x,t) &= n + \delta n(x,t), \\ 
    j(x,t) &= \delta j(x,t), \\
    e(x,t) &= e + \delta e(x,t) ,
\end{align}
and assuming a uniform external potential, \( V(x) = \mathrm{const.} \), yields 
\begin{equation}
    \partial_t \delta q(x,t) + A \partial_x \delta q(x,t) = 0 ,
    \label{e:linearEuler}
\end{equation}
where 
\begin{align}
    \delta q(x,t) &= 
    \begin{pmatrix}
        \delta n(x,t) \\
        \delta j(x,t) \\
        \delta e(x,t) 
    \end{pmatrix} , \\
    A &= 
    \begin{pmatrix}
        0 & 1 & 0 \\
        ( \partial P / \partial n )_u / m & 0 & ( \partial P / \partial u )_n / m \\
        0 & m h & 0
    \end{pmatrix} .
\end{align}
Here, \( u = e - m j^2/ 2 n \) denotes the internal energy density, \( P \) the thermodynamic pressure and \( h \) the specific enthalpy.
Diagonalizing the matrix \( A \) reveals three hydrodynamic normal modes, with characteristic velocities \( c_0 = 0 \) and \( c_\pm = \pm c_s \), where \( c_s^2 = (\partial P / \partial n)_s / m \) is the square of the speed of sound~\cite{Landau_FluidMechanics}.
These three modes correspond to a stationary entropy wave and two counter-propagating sound waves.

As these modes involve different combinations of particle-number, momentum, and energy perturbations, their analysis requires a physically meaningful way of comparing these quantities.
Owing to the principle of entropy maximization, perturbations away from the homogeneous thermal background state are naturally characterized by their associated entropy cost. 
Since the entropy density \( \sigma(x,t) \) is a concave thermodynamic potential~\cite{BenzoniGavage_MultidimensionalHyperbolic}, the entropy cost of small perturbations is governed by the local curvature of the entropy density at the background state, \( \sigma \),
\begin{equation}
    \delta^2 \sigma(x,t) = - \frac{1}{2} [\delta q(x,t)]^T H [\delta q(x,t)] ,
    \label{e:entropyCost}
\end{equation}
where 
\begin{equation}
    H_{ij}(n,j,e) = - \left. \frac{\partial^2 \sigma}{\partial q_i \partial q_j} \right|_{(n,j=0,e)}
\end{equation}
is the symmetric inverse susceptibility matrix.
The necessary derivatives follow from \cref{e:firstLaw}, combined with \( u = e - m j^2/ 2 n \).
Using standard thermodynamic identities, one obtains
\begin{equation}
    H = \frac{1}{m n c_L T^2}
    \begin{pmatrix}
        \left( \frac{\partial u}{\partial n} \right)_T^2 + \frac{m c_L T}{n \kappa_T} & 0 & - \left( \frac{\partial u}{\partial n} \right)_T \\
        0 & m^2 c_L T & 0 \\
        - \left( \frac{\partial u}{\partial n} \right)_T & 0 & 1
    \end{pmatrix} ,
\end{equation}
where \( c_L \) denotes the specific heat capacity at constant length, and \( \kappa_T \) the isothermal compressibility.
Likewise, the curvature of the entropy current density \( v \sigma \), \cref{e:eulerSigmaAppendix}, where \( v = j / n \), defines the symmetric matrix 
\begin{equation} 
    K_{ij} = - \left. \frac{\partial^2 (v \sigma)} {\partial q_i \partial q_j} \right|_{(n,j=0,e)} , 
\end{equation} 
which factorizes the linearized Euler matrix according to \( A = K H \).

Introducing the entropy-normalized perturbation \( \delta\tilde{q}(x,t) = \sqrt{H} \delta q(x,t) \) recasts the linearized Euler equations~\eqref{e:linearEuler} in the symmetric form~\cite{BenzoniGavage_MultidimensionalHyperbolic}
\begin{equation}
    \partial_t \delta\tilde{q}(x,t) + [ \sqrt{H} K \sqrt{H} ] \partial_x \delta\tilde{q}(x,t) = 0 .
\end{equation}
In GHD, analogous hydrodynamic matrices arise from the generalized free energy and are discussed in \citeRef{Doyon_LectureNotesGeneralised}.

Since we consider perturbations about a thermal background state, it is convenient to parameterize the system in terms of particle number density \( \delta n(x,t) \), bulk velocity \( \delta v(x,t) \), and temperature \( \delta T(x,t) \) perturbations.
The transformation to these thermodynamic variables is given by \( \delta w(x,t) = M^{-1} \delta q(x,t) \), where \( M \) denotes the transformation matrix evaluated at the background state,
\begin{equation}
    \delta w = 
    \begin{pmatrix}
        \delta n(x,t) \\
        \delta v(x,t) \\
        \delta T(x,t)
    \end{pmatrix} ,
    \quad 
    M = 
    \begin{pmatrix}
        1 & 0 & 0 \\
        0 & n & 0 \\
        \left( \frac{\partial u}{\partial n} \right)_T & 0 & m n c_L
    \end{pmatrix} .
\end{equation}
Performing the corresponding change of variables from \( \delta q(x,t) \) to \( \delta w(x,t) \) in \cref{e:entropyCost} yields the entropy density curvature \( G = M^T H M \) in the thermodynamic variables \( \delta w(x,t) \).
The resulting entropy-normalized perturbations \( \delta\tilde{w}(x,t) = \sqrt{G} \delta w(x,t) \) are
\begin{align}
    \delta\tilde{n}(x,t) &= \frac{1}{\sqrt{T \kappa_T}} \frac{\delta n(x,t)}{n} , \\
    \delta\tilde{v}(x,t) &= \sqrt{\frac{m n}{T}} \delta v(x,t) , \\
    \delta\tilde{T}(x,t) &= \sqrt{m n c_L} \frac{\delta T(x,t)}{T} .
\end{align}
In these coordinates, the entropy cost is isotropic, allowing perturbations in density, velocity, and temperature to be compared on equal footing.

The transformed hydrodynamic equations 
\begin{math}
    \partial_t \delta\tilde{w}(x,t) + \tilde{A} \partial_x \delta\tilde{w}(x,t) = 0
\end{math} 
are governed by the symmetric matrix
\begin{equation}
    \tilde{A} =
    \begin{pmatrix}
        0 & \frac{1}{\sqrt{m n \kappa_T}} & 0 \\
        \frac{1}{\sqrt{ mn \kappa_T}} & 0 & \sqrt{\frac{T}{m^2 n^2 c_L}} \left( \frac{\partial P}{\partial T} \right)_{n} \\ 
        0 & \sqrt{\frac{T}{m^2 n^2 c_L}} \left( \frac{\partial P}{\partial T} \right)_{n} & 0
    \end{pmatrix} .
\end{equation}
Consequently, the perturbation can be expanded in the orthonormal eigenvectors of \( \tilde{A} \),
\begin{align}
    \begin{pmatrix}
        \delta\tilde{n} \\ \delta\tilde{v} \\ \delta\tilde{T}
    \end{pmatrix}
    =&
    \left[ \sqrt{1-\Gamma} \delta\tilde{n} - \sqrt{\Gamma} \delta\tilde{T} \right]
    \begin{pmatrix}
        \sqrt{1-\Gamma} \\ 0 \\ -\sqrt{\Gamma}
    \end{pmatrix} \notag\\
    +& \left[ \sqrt{\frac{\Gamma}{2}} \delta\tilde{n} - \frac{\delta\tilde{v}}{\sqrt{2}} + \sqrt{\frac{1-\Gamma}{2}} \delta\tilde{T} \right]
    \begin{pmatrix}
        \sqrt{\frac{\Gamma}{2}} \\ -\frac{1}{\sqrt{2}} \\ \sqrt{\frac{1-\Gamma}{2}}
    \end{pmatrix} \notag\\ 
    +& \left[ \sqrt{\frac{\Gamma}{2}} \delta\tilde{n} + \frac{\delta\tilde{v}}{\sqrt{2}} + \sqrt{\frac{1-\Gamma}{2}} \delta\tilde{T} \right]
    \begin{pmatrix}
        \sqrt{\frac{\Gamma}{2}} \\ \frac{1}{\sqrt{2}} \\ \sqrt{\frac{1-\Gamma}{2}}
    \end{pmatrix} ,
    \label{e:CHDdecomposition}
\end{align}
where we introduced the ratio of the heat capacities at constant length and pressure, \( \Gamma = c_L / c_P \).
The first eigenvector corresponds to the entropy wave, while the remaining two correspond to left- and right-moving sound waves.
The entropy-wave fraction is the squared projection of the initial perturbation onto the entropy eigenvector, normalized by the sum of the squared projections onto all hydrodynamic eigenvectors:
\begin{equation}
    R = \frac{ \left[ \sqrt{1-\Gamma} \delta\tilde{n} - \sqrt{\Gamma} \delta\tilde{T} \right]^2 }{ ( \delta\tilde{n} )^2 + ( \delta\tilde{v} )^2 + ( \delta\tilde{T} )^2 } .
    \label{e:appendixEntropyFraction}
\end{equation}
Expressing the normalized perturbations in terms of the original variables yields \cref{e:entropyFraction} of the main text.

For an initial pure density perturbation, \( \delta\tilde{n} \neq 0 \), \( \delta\tilde{v} = 0 \), \( \delta\tilde{T} = 0 \), the entropy-wave fraction~\eqref{e:appendixEntropyFraction} simplifies to \( R = 1 - \Gamma \).
In addition, the entropy-wave projection coefficient in \cref{e:CHDdecomposition} reduces to \( \sqrt{ 1 - \Gamma } \delta\tilde{n} \).
Since the density component of the entropy-wave eigenvector is \( \sqrt{ 1 - \Gamma } \), the stationary density contribution carried by the entropy wave becomes \( 1 - \Gamma \).
The stationary density bump therefore retains a fraction \( R \) of the initial density-perturbation amplitude.

\section{Low-temperature expansion of the entropy-wave fraction for pure density perturbations}
\label{s:appendixFreeEnergy}

In this appendix, we derive the quadratic low-temperature scaling of the entropy-wave fraction~\eqref{e:entropyFractionDensityPerturbation} and its interaction-dependent prefactor, quoted in \cref{s:entropyGHD} in \cref{e:entropyFractionLuttinger}.

The low-temperature expansion of the free energy \( F(N,L,T) \) in the Lieb-Liniger model takes the universal form~\cite{Panfil_LocalPropertiesRapidity}
\begin{equation}
    F = N \frac{\hbar^2 n^2}{2m} \left[ e(\gamma) - \frac{K(\gamma)}{12} \tau^2 + C_4(\gamma) \tau^4 + \mathcal{O}(\tau^6) \right] ,
\end{equation}
where \( e(\gamma) \) denotes the dimensionless ground-state energy per particle, in units of \( \hbar^2 n^2/(2m) \), \( K(\gamma) \) the Luttinger liquid parameter, and \( C_4(\gamma) \) the coefficient of the subleading quartic thermal correction.
Using this expansion, we evaluate the entropy-wave fraction associated with pure density perturbations, \cref{e:entropyFractionDensityPerturbation}, \( R = 1 - c_L / c_P \), for arbitrary interaction strength \( \gamma \) at low temperature.

The entropy-wave fraction depends explicitly on the specific heat capacity at constant length \( c_L = T ( \partial S / \partial T )_{L,N} / mN \), where \( S \) is the entropy of the system.
Employing the thermodynamic relation \( S = - ( \partial F / \partial T )_{L,N} \) together with the above free-energy expansion yields~\cite{Panfil_LocalPropertiesRapidity}
\begin{equation}
    c_L = \frac{\kb}{m} \left[ \frac{K(\gamma)}{6} \tau - 12 C_4(\gamma) \tau^3 + \mathcal{O}(\tau^5) \right] .
\end{equation}

In addition to \( c_L \), the entropy-wave fraction depends on the specific heat capacity at constant pressure \( c_P \). 
Since the free energy is expressed as \( F(N,L,T) \), it is convenient to determine \( c_P \) through its thermodynamic relation to \( c_L \)~\cite{Callen_ThermodynamicsIntroductionThermostatistics},
\begin{equation}
    c_P - c_L = - \frac{T}{m N} \left( \frac{\partial P}{\partial T} \right)_{L,N}^2 \left( \frac{\partial L}{\partial P} \right)_{T,N} ,
\end{equation}
which involves derivatives of the pressure \( P = - ( \partial F / \partial L )_{T,N} \).
For the pressure derivative \( (\partial P/\partial L)_{T,N} \), whose inverse appears above, the leading-order contribution is related to the zero-temperature speed of sound through
\begin{math}
    c^2_{s,0} = - L ( \partial P / \partial L )_{T,N} / m n \vert_{T=0}
\end{math}~\cite{Lieb_ExactAnalysisInteracting_1},
with the speed of sound related to the Luttinger liquid parameter through
\begin{math}
    K = \pi \hbar n / m c_{s,0}
\end{math}~\cite{Haldane_EffectiveHarmonicFluid}
in Galilean-invariant systems.
Employing the above relation to rewrite \( (\partial P/\partial L)_{T,N}\vert_{T=0} \) in terms of \( K(\gamma) \), and evaluating its higher-order corrections together with \( (\partial P/\partial T)_{L,N} \) from the low-temperature free-energy expansion, one obtains
\begin{equation}
    c_P - c_L = \frac{\kb}{m} \tau^3 \frac{K^4(\gamma)}{72 \pi^2} \left[ \frac{\partial\ln(\gamma^2 K(\gamma))}{\partial\ln(\gamma)} \right]^2 + \mathcal{O}(\tau^5) .
\end{equation}

Combining the above results for \( c_L \) and \( c_P \) yields
\begin{equation}
    R = \tau^2 \frac{K^3(\gamma)}{12 \pi^2} \left[ \frac{\partial\ln(\gamma^2 K(\gamma))}{\partial\ln(\gamma)} \right]^2 + \mathcal{O}(\tau^4),
\end{equation}
the result quoted in the main text, \cref{e:entropyFractionLuttinger}.

\section{Derivation of the relative spread of effective velocity in GHD}
\label{s:appendixSigmaRel}

In \cref{s:soundGHD}, we introduced the relative spread of the effective-velocity spectrum, \( \sigmarel = \sigma_v / \mu_v \), as a measure of the applicability of CHD to initially localized pure density perturbations in the thermal Lieb-Liniger gas.
Here, \( \sigma_v \) and \( \mu_v \) denote the standard deviation, \cref{e:vEffStd}, and mean value, \cref{e:vEffExpected}, of the effective-velocity spectrum, respectively.
In this appendix, we derive the low-temperature behavior of \( \sigmarel \) and express the result in terms of the dimensionless temperature \( \tau \), dimensionless interaction strength \( \gamma \) and the Luttinger liquid parameter \( K(\gamma) \).

As discussed in the main text, the effective velocity at each rapidity is weighted by the probability density \( p(\lambda) \), \cref{e:vEffWeight}.
Rewriting \( p(\lambda) \) in terms of the negative of the response kernel~\eqref{e:deltaFilling},
\begin{equation}
    R(\lambda) = \frac{1}{4 \kb T \cosh^2(\varepsilon(\lambda) / 2 \kb T)},
\end{equation}
yields
\begin{equation}
    p(\lambda) = N_p f^3(\lambda) R(\lambda) ,
    \label{e:vEffSpectrumAppendix}
\end{equation}
where \( N_p \) is the normalization constant.
This form is convenient for the following analysis as it makes the temperature dependence explicit.
At low temperatures and for positive rapidities, \( R(\lambda) \) becomes strongly localized around the positive critical rapidity \( \lambdaCrit \), such that the local behavior of the pseudoenergy is sufficient to capture the kernel,
\begin{equation}
    R(\lambda) \approx \frac{1}{4 \kb T \cosh^2\left( \varepsilon'(\lambdaF) (\lambda - \lambdaCrit) / 2 \kb T \right)} ,
\end{equation}
where \( \varepsilon'(\lambdaF) \equiv \partial_\lambda \varepsilon(\lambda) |_{\lambda = \lambdaF} \).

This approximation allows the required moments of the effective-velocity spectrum~\eqref{e:vEffSpectrumAppendix} to be evaluated analytically.
To obtain \( \mu_v \) and \( \sigma_v \), we first consider the general \( n \)th moment,
\begin{widetext}
\begin{equation}
    \braket{v^n}
    = \intd{\lambda}{0}{\infty} [ \veff(\lambda) ]^n p(\lambda)
    \approx N_p \intd{\lambda}{0}{\infty} \frac{[ \veff(\lambda) ]^n f^3(\lambda) }{4 \kb T \cosh^2\left(\varepsilon'(\lambdaCrit) (\lambda - \lambdaCrit) / 2 \kb T \right)} .
    \label{e:defMomentum}
\end{equation}
The quantities entering \( \sigmarel \) are then recovered from the first two moments via \( \mu_v = \braket{v} \)~\eqref{e:vEffExpected} and \( \sigma_v^2 = \braket{v^2} - \braket{v}^2 \)~\eqref{e:vEffStd}, while the normalization constant \( N_p \) is fixed by the zeroth moment, \( \braket{v^0} = 1 \).

Since the contribution from the excluded negative rapidities is negligible, the integration domain may be extended to the entire rapidity axis.
Following \citeRef{Bertini_LowtemperatureTransport}, we evaluate the resulting integral by expanding the prefactor of the kernel about \( \lambdaCrit \), 
\begin{equation}
    [ \veff(\lambda) ]^n f^3(\lambda) = \sum_{k=0}^{\infty} \frac{1}{k!} \left.\frac{\partial^k ([ \veff(\lambda) ]^n f^3(\lambda))}{\partial \lambda^k}\right|_{\lambda=\lambdaCrit} (\lambda - \lambdaCrit)^k ,
\end{equation}
and substituting this expansion into the expression for the \( n \)th moment,
\begin{align}
    \braket{v^n}
    \approx& N_p \sum_{k=0}^\infty \frac{1}{k!} \left.\frac{\partial^k ([ \veff(\lambda) ]^n f^3(\lambda))}{\partial \lambda^k}\right|_{\lambda=\lambdaCrit} \intd{\lambda}{-\infty}{\infty} \frac{ (\lambda - \lambdaCrit)^k }{4 \kb T \cosh^2( \varepsilon'(\lambdaCrit) (\lambda - \lambdaCrit) / 2 \kb T )} \\
    \approx& \frac{N_p}{\varepsilon'(\lambdaCrit)} \left\lbrace [ \veff(\lambdaCrit) ]^n f^3(\lambdaCrit) + \frac{\pi^2}{6} \left(\frac{\kb T}{\varepsilon'(\lambdaCrit)}\right)^2 \left.\frac{\partial^2 ([ \veff(\lambda) ]^n f^3(\lambda))}{\partial \lambda^2}\right|_{\lambda=\lambdaCrit} \right\rbrace ,
\end{align}
\end{widetext}
where, in the final step, the integrals were evaluated and terms of order \( T^4 \) and higher were neglected.

Substituting the first two moments into the definition \( \sigmarel = \sigma_v / \mu_v \) yields
\begin{equation}
    \sigmarel = \frac{\pi}{\sqrt{3}} \frac{\kb T}{\varepsilon'(\lambdaCrit)} \frac{1}{\veff(\lambdaCrit)} \left.\frac{\partial \veff(\lambda)}{\partial \lambda}\right|_{\lambda=\lambdaCrit} + \mathcal{O}(T^3) .
    \label{e:sigmarelInitial}
\end{equation}
The derivatives are left explicit at this stage and will subsequently be expressed in terms of the universal low-energy parameters of the Lieb-Liniger gas.

\citeRef{Bertini_LowtemperatureTransport} showed that, in the low-temperature limit, the critical rapidity \( \lambdaCrit \) coincides with the Fermi rapidity \( \lambdaF \) up to quadratic corrections in temperature. 
Likewise, the finite-temperature effective velocity at \( \lambdaF \) differs from the ground-state Fermi velocity \( v_F \) only at order \( T^2 \).
Since these corrections enter at an order beyond the accuracy of the present expansion, \( \lambdaCrit \) and \( \veff(\lambdaCrit) \) may be replaced by their ground-state counterparts \( \lambdaF \) and \( v_F \).

In the following, we express \( \sigmarel \) in terms of the particle number density \( n \) and the Luttinger liquid parameter \( K \).
We first rewrite the Fermi velocity \( v_F \) in terms of \( n \) and \( K \):
owing to the Galilean invariance of the Lieb-Liniger gas, they are related by~\cite{Haldane_EffectiveHarmonicFluid}:
\begin{equation}
    v_F = \frac{\pi \hbar}{m} \frac{n}{K} .
    \label{e:vEffRewrite}
\end{equation}
We next insert the identity for the derivative of the pseudoenergy at the Fermi rapidity, rederived in \cref{s:suppGHD} of \citeRef{SuppMatEulerApp},
\begin{equation}
    \varepsilon'(\lambdaF) = m \dr{\id}(\lambdaF) .
    \label{e:pseudoEnergyDeriv}
\end{equation}
The quantity \( \dr{\id}(\lambda) \) denotes the dressed identity function. 
In the ground state, the dressing operation is defined by~\cite{CastroAlvaredo_EmergentHydrodynamicsIntegrable}
\begin{equation}    
    \dr{g}(\lambda) = g(\lambda) + \int_{-\lambdaF}^{\lambdaF} \frac{\dd{\lambda'}}{2\pi} \theta(\lambda,\lambda') \dr{g}(\lambda') ,
\end{equation}
where \( \theta(\lambda,\lambda') \) denotes the Lieb-Liniger scattering kernel.
\( \dr{\id}(\lambda) \) and \( \dr{1}(\lambda) \) are obtained by dressing the identity function \( \id(\lambda) = \lambda \) and the constant function \( 1(\lambda) = 1 \), respectively.
The dressed identity function in \cref{e:pseudoEnergyDeriv} can be eliminated in favor of the Fermi velocity through~\cite{CastroAlvaredo_EmergentHydrodynamicsIntegrable}
\begin{equation}
    v_F = \veff(\lambdaF) = \frac{\dr{\id}(\lambdaF)}{\dr{1}(\lambdaF)} .
    \label{e:vEff}
\end{equation}
Together with \cref{e:vEffRewrite}, this rewrites \cref{e:pseudoEnergyDeriv} as
\begin{equation}
    \varepsilon'(\lambdaF) = m v_F \dr{1}(\lambdaF) = \pi \hbar \frac{n}{\sqrt{K}} ,
\end{equation}
where, in the last step, we expressed \( \dr{1}(\lambdaF) \) in terms of the Luttinger liquid parameter through the identity~\cite{Korepin_QuantumInverseScattering}
\begin{equation}
    [ \dr{1}(\lambdaF) ]^2 = K .
    \label{e:dressedOneRewrite}
\end{equation}
Substituting the relations derived above into \cref{e:sigmarelInitial} yields
\begin{equation}
    \sigmarel = \frac{\tau}{2 \sqrt{3} \pi} \sqrt{K^3} \left.\frac{\partial \veff(\lambda)}{\partial \lambda}\right|_{\lambda=\lambdaF} + \mathcal{O}(\tau^3) .
    \label{e:sigmarelIntermediate}
\end{equation}

The remaining task is to express \( \left. \partial \veff(\lambda) / \partial \lambda \right|_{\lambda=\lambdaF} \) in terms of the variables \( n \) and \( K \).
This derivative probes the variation of the effective velocity around the Fermi point for a fixed Fermi sea and evaluates to (see \cref{s:suppDressingDerivative} of \citeRef{SuppMatEulerApp})
\begin{equation}
    \left. \frac{\partial \veff(\lambda)}{\partial \lambda} \right|_{\lambda=\lambdaF}
    = 1 - \frac{v_F}{\pi} \dr{\theta}(\lambdaF,-\lambdaF) ,
\end{equation}
where \( \dr{\theta}(\lambda,-\lambdaF) \) denotes the dressed scattering kernel, determined by
\begin{equation}
    \dr{\theta}(\lambda,\lambda')
    = \theta(\lambda,\lambda') + \int_{-\lambdaF}^{\lambdaF} \frac{\dd{\lambda''}}{2\pi} \theta(\lambda,\lambda'') \dr{\theta}(\lambda'',\lambda') .
\end{equation}
By contrast, the Fermi velocity \( v_F = \veff(\lambdaF) \), whose dependence on \( n \) and \( K \) is already established through \cref{e:vEffRewrite}, follows the Fermi boundary.
Its derivative accounts both for the displacement of the boundary of the Fermi sea and for the corresponding change in the rapidity at which the effective velocity is evaluated.
It reads~\cite{SuppMatEulerApp}
\begin{equation}
    \frac{\dd v_F}{\dd \lambdaF} 
    = 1 - \frac{2v_F}{\pi} \dr{\theta}(\lambdaF,-\lambdaF) .
\end{equation}
Comparing the two expressions yields
\begin{equation}
    \left.\frac{\partial \veff(\lambda)}{\partial \lambda}\right|_{\lambda=\lambdaF}
    = \frac{1}{2} \left[ \frac{\dd v_F}{\dd \lambdaF} + 1 \right] ,
    \label{e:relationFermiGHD}
\end{equation}
allowing the derivative entering \( \sigmarel \) to be replaced by the derivative of \( v_F \).

The Fermi velocity, \cref{e:vEffRewrite}, may be regarded as a function of the density alone, \( v_F = v_F(n) \), since for fixed interaction strength \( g \), the dimensionless interaction strength \( \gamma \) is uniquely determined by \( n \) through \cref{e:dimlessParameter}, and the Luttinger liquid parameter satisfies \( K = K(\gamma) \).
Hence,
\begin{equation}
    \frac{\dd v_F}{\dd \lambdaF} = \frac{\dd v_F}{\dd n} \frac{\dd n}{\dd \lambdaF} .
    \label{e:DvfDlambdaF}
\end{equation}
The first factor follows directly from \cref{e:vEffRewrite},
\begin{equation}
    \frac{\dd v_F}{\dd n} 
    = \frac{\pi \hbar}{m} \left[ \frac{1}{K} - \frac{n}{K^2} \frac{\partial K}{\partial n} \right] 
    = \frac{\pi \hbar}{m} \frac{1}{K} \left[ 1 + \frac{\gamma}{K} \frac{\partial K}{\partial \gamma} \right] ,
    \label{e:DvfDn}
\end{equation}
where we rewrote the result in terms of \( \gamma \) and \( K(\gamma) \).

For the second factor, we express the density as a function of the Fermi rapidity.
Combining \cref{e:vEff,e:vEffRewrite,e:dressedOneRewrite} yields
\begin{equation}
    n(\lambdaF) = \frac{m}{\pi \hbar} \dr{\id}(\lambdaF) \dr{1}(\lambdaF) .
\end{equation}
Using the derivative of dressed functions along the Fermi boundary~\cite{SuppMatEulerApp},
\begin{equation}
     \frac{\dd \dr{g}(\lambdaF)}{\dd \lambdaF} 
    = \dr{[\partial_\lambda g]}(\lambdaF) + \frac{1}{\pi} \dr{\theta}(\lambdaF,-\lambdaF) \dr{g}(-\lambdaF) ,
\end{equation}
together with the parity relations in the ground state, \( \dr{1}(-\lambda) = \dr{1}(\lambda) \) and \( \dr{\id}(-\lambda) = -\dr{\id}(\lambda) \) (see \cref{s:suppSymmetries} in \citeRef{SuppMatEulerApp}), we obtain
\begin{equation}
    \frac{\dd n}{\dd \lambdaF} 
    = \frac{m}{\pi \hbar} [ \dr{1}(\lambdaF) ]^2 
    = \frac{m}{\pi \hbar} K .
    \label{e:DnDlambdaF}
\end{equation}
The final equality follows from the identity in \cref{e:dressedOneRewrite}.
Combining \cref{e:DnDlambdaF,e:DvfDn} completes the evaluation of the Fermi-velocity derivative~\eqref{e:DvfDlambdaF},
\begin{equation}
    \frac{\dd v_F}{\dd \lambdaF} = 1 + \frac{\gamma}{K} \frac{\partial K}{\partial \gamma} .
\end{equation}
Using the relation between the effective-velocity and Fermi-velocity derivatives, \cref{e:relationFermiGHD}, we obtain
\begin{equation}
    \left.\frac{\partial \veff(\lambda)}{\partial \lambda}\right|_{\lambda=\lambdaF}
    = \frac{1}{2} \left[ 2 + \frac{\gamma}{K} \frac{\partial K}{\partial \gamma} \right]
    = \frac{1}{2} \frac{\partial \ln(\gamma^2 K)}{\partial \ln(\gamma)} .
\end{equation}
Together with \cref{e:sigmarelIntermediate}, this finally yields the low-temperature relative spread of the effective-velocity spectrum,
\begin{equation}
    \sigmarel = \frac{\tau}{4 \sqrt{3} \pi} \sqrt{K^3(\gamma)} \frac{\partial \ln(\gamma^2 K(\gamma))}{\partial \ln(\gamma)} + \mathcal{O}(\tau^3) ,
\end{equation}
which is quoted in the main text as \cref{e:ghdLuttinger}.

\section{Reformulation of CHD in terms of particle number density, bulk velocity and temperature}
\label{s:appendixHydrodynamicEq}

For the numerical simulations in \cref{f:compareGhdChd}, it is convenient to formulate CHD in terms of the particle number density \( n(x,t) \), bulk velocity \( v(x,t) \), and temperature \( T(x,t) \), since the initial thermal state and the analytical thermodynamic EoS of \citeRef{Kerr_AnalyticThermodynamicProperties} are naturally expressed in terms of density and temperature. 
This appendix summarizes the corresponding reformulation.

The evolution equation for the particle number density is provided by \cref{e:eulerN}.
Using this equation and \( v(x,t) = j(x,t) / n(x,t) \), we can rewrite the momentum conservation law, \cref{e:eulerJ}, as an evolution equation for the bulk velocity~\cite{Bird_TransportPhenomena,Pethick_BoseEinsteinCondensation},
\begin{align}
    m n(x,t) [ \partial_t v(x,t) + v(x,t) \partial_x v(x,t) ] \notag\\
    = - \partial_x P(x,t) - n(x,t) \partial_x V(x) .
    \label{e:eulerVAppendix}
\end{align}
The temperature equation reads~\cite{Bird_TransportPhenomena},
\begin{align}
    &m n(x,t) c_L(x,t) [ \partial_t T(x,t) + v(x,t) \partial_x T(x,t)] \notag\\
    =&- T(x,t) \left( \frac{\partial P(x,t)}{\partial T(x,t)} \right)_{n(x,t)} \partial_x v(x,t) .
    \label{e:eulerTAppendix}
\end{align}
as rederived in \cref{s:suppTemperatureEq} of \citeRef{SuppMatEulerApp}.
Once supplemented by the EoSs for \( P(n,T) \) and \( c_L(n,T) \), \cref{e:eulerN,e:eulerVAppendix,e:eulerTAppendix} form a closed system of hydrodynamic equations.

\bibliography{Bib_Euler.bib}

\clearpage

\renewcommand\thesection{S\Alph{section}}
\renewcommand{\theHsection}{S\Alph{section}}
\setcounter{section}{0}
\renewcommand\theequation{S\Alph{section}\arabic{equation}}
\renewcommand{\theHequation}{S\Alph{section}.\arabic{equation}}
\setcounter{equation}{0} 
\renewcommand\thefigure{S\arabic{figure}}
\renewcommand{\theHfigure}{S\arabic{figure}}
\setcounter{figure}{0} 

\newenvironment{largebf}
    {\par\begingroup\large\bfseries}
    {\par\endgroup}

\renewcommand{\appendixname}{}

\crefalias{section}{supp}

\onecolumngrid 
\begin{center}
    \begin{largebf}
        Supplemental Material for ``When can the evolution of a \\
        finite-temperature Lieb-Liniger gas be approximated by Euler hydrodynamics?''
    \end{largebf}
    \vspace{\baselineskip}
    C. Dittrich, R. S. Watson, E. Laird, and K. V. Kheruntsyan
    \vspace{\baselineskip}
\end{center}
\twocolumngrid

\section{Thermal states in the GHD framework}
\label{s:suppGHD}

In \cref{s:soundGHD,s:entropyGHD}, hydrodynamic modes of a thermal Lieb-Liniger gas are studied within the framework of GHD.
This appendix summarizes the construction of thermal equilibrium states based on Yang-Yang's thermodynamic Bethe ansatz~\cite{Yang_ThermodynamicsOneDimensionalSystem} and introduces the dressing formalism used throughout the analysis in \cref{s:suppVEff,s:suppLinearisedChargeGHD,s:suppSymmetries,s:suppGhdCLCP,s:suppDressingDerivative}.

A local equilibrium state is completely characterized by its filling function \( \vartheta(\lambda;x,t) \). 
For a thermal state at temperature \( T \), the filling is parametrized by the pseudoenergy \( \varepsilon(\lambda; x,t) \) through \cref{e:thermalFilling}. 
The pseudoenergy itself is determined by the self-consistent equation~\cite{Yang_ThermodynamicsOneDimensionalSystem}
\begin{equation}
    \varepsilon(\lambda)
    = e(\lambda) - \kb T \int \frac{\dd{\lambda'}}{2\pi} \theta(\lambda,\lambda') \ln\left( 1 + \exp\left[ - \frac{\varepsilon(\lambda')}{\kb T} \right] \right) ,
    \label{e:appendixTBA}
\end{equation}
where spatial and temporal dependencies are omitted, as only local states are discussed.
\Cref{e:appendixTBA} depends on the two-body scattering kernel~\cite{Lieb_ExactAnalysisInteracting}
\begin{equation}
    \theta(\lambda,\lambda') = \frac{\hbar}{g}\ \frac{2}{1 + \left(\frac{\hbar(\lambda-\lambda')}{g}\right)^2} ,
    \label{e:scatteringKernel}
\end{equation}
which is symmetric under particle exchange and parity,
\begin{equation}
    \theta(\lambda,\lambda') = \theta(\lambda',\lambda) = \theta(-\lambda,-\lambda') > 0 .
    \label{e:scatteringKernelSymmetry}
\end{equation}
The quasiparticle  energy entering \cref{e:appendixTBA} is given by~\cite{Yang_ThermodynamicsOneDimensionalSystem}
\begin{equation}
    e(\lambda) = - \mu + \frac{m\lambda^2}{2} ,
    \label{e:bareEnergy}
\end{equation}
where \( \mu\) denotes the chemical potential.

Having determined the thermal filling function, we next convert it into the quasiparticle density \( f_p(\lambda) \) from which conserved charge and current densities are calculated using \cref{e:ghdCharges,e:ghdCurrent}.
Through \cref{e:fillingFunction}, obtaining \( f_p(\lambda) \) additionally requires the density of states \( f(\lambda) \), which satisfies~\cite{Yang_ThermodynamicsOneDimensionalSystem}
\begin{equation}
    f(\lambda) = \frac{m}{2\pi \hbar} + \int \frac{\dd\lambda'}{2\pi}\, \theta(\lambda, \lambda') \vartheta(\lambda') f(\lambda') .
    \label{e:densityStates}
\end{equation}

Integral equations of this form occur repeatedly in GHD and motivate the definition of the dressing equation~\cite{CastroAlvaredo_EmergentHydrodynamicsIntegrable}
\begin{equation}
    \dr{g}(\lambda) = g(\lambda) + \int \frac{\dd\lambda'}{2\pi}\, \theta(\lambda, \lambda') \vartheta(\lambda') \dr{g}(\lambda') .
    \label{e:dressingOperator}
\end{equation}
In this notation, the density of states is simply proportional to the dressed counterpart of the constant function \( 1(\lambda) = 1 \), i.e.,
\begin{equation}
    f(\lambda) = \frac{m}{2\pi \hbar} \dr{1}(\lambda) .
    \label{e:dressedOne}
\end{equation}
Physically, dressing incorporates the effect of interactions and maps bare single-particle quantities onto their effective many-body counterparts.

The effective velocity appears as a dressed analogue of the group velocity of a free particle in an interacting many-body background.
It is defined as the ratio of the dressed derivatives of the energy \( \mathsf{e}(\lambda) = m\lambda^2 / 2 \) and momentum \( \mathsf{p}(\lambda) = m\lambda \)~\cite{CastroAlvaredo_EmergentHydrodynamicsIntegrable,Bertini_TransportOutEquilibrium},
\begin{equation}
    \veff(\lambda) = \frac{\dr{(\partial_\lambda \mathsf{e})}(\lambda)}{\dr{(\partial_\lambda \mathsf{p})}(\lambda)} = \frac{\dr{\id}(\lambda)}{\dr{1}(\lambda)} ,
    \label{e:vEffSupp}
\end{equation}
where we introduced \( \dr{\id}(\lambda) \), which is the dressed counterpart of the identity function \( \id(\lambda) = \lambda \). 

Throughout this work, thermal states are specified by their particle number density \( n \) and temperature \( T \). 
The pseudoenergy equation~\eqref{e:appendixTBA}, on the other hand, is parametrized by the chemical potential \( \mu \) and \( T \). 
For a fixed temperature, a given chemical potential determines the density \( n \) through the above sequence
\begin{math}
    \mu 
    \rightarrow \varepsilon(\lambda)
    \rightarrow \vartheta(\lambda)
    \rightarrow f(\lambda)
    \rightarrow f_{\mathrm p}(\lambda) 
\end{math}
together with
\begin{math}
    n = \intd{\lambda} f_p(\lambda) 
\end{math},
corresponding to \cref{e:ghdCharges} with the single-particle eigenvalue \( h(\lambda) = 1 \).
Conversely, for a prescribed density and temperature, the chemical potential is fixed by requiring that the resulting density \( n \) match the prescribed value.
The corresponding solution of \cref{e:appendixTBA} then defines the thermal state.
To quantify the change in density induced by a variation of the chemical potential, we differentiate \cref{e:appendixTBA} with respect to \( \mu \), obtaining~\cite{Doyon_DrudeWeightLieb}
\begin{equation}
    \frac{\partial \varepsilon(\lambda)}{\partial \mu}
    = - \dr{1}(\lambda) = - \frac{2 \pi \hbar}{m} f(\lambda) ,
    \label{e:appendixDeltaMu}
\end{equation}
where the first equality follows from \cref{e:dressingOperator}, and the second equality from \cref{e:dressedOne}.

Changes of the filling function with rapidity are induced by variations of the pseudoenergy in rapidity.
Differentiating the defining equation~\eqref{e:appendixTBA}, exploiting the symmetry of the scattering kernel~\eqref{e:scatteringKernel}, \( \partial_\lambda \theta(\lambda,\lambda') = - \partial_{\lambda'} \theta(\lambda,\lambda') \), and integrating by parts yields
\begin{align}
    & \frac{\partial \varepsilon(\lambda)}{\partial \lambda}
    = \frac{\partial e(\lambda)}{\partial \lambda} \notag\\
    &\quad + \kb T \int \frac{\dd{\lambda'}}{2\pi} \frac{\partial \theta(\lambda,\lambda')}{\partial \lambda'} \ln( 1 + \exp[ - \varepsilon(\lambda') / \kb T ] ) \notag\\
    &= \frac{\partial e(\lambda)}{\partial \lambda} + \int \frac{\dd\lambda'}{2\pi}\, \theta(\lambda, \lambda') \vartheta(\lambda') \frac{\partial \varepsilon(\lambda')}{\partial \lambda'}
    = \dr{[\partial_\lambda e]}(\lambda) ,
    \label{e:derivativePseudoEnergy}
\end{align}
where the final equality follows from the definition of the dressing equation~\eqref{e:dressingOperator}.
Evaluating \cref{e:derivativePseudoEnergy} at the Fermi rapidity for the  quasiparticle energy~\eqref{e:bareEnergy} results in (see Supplemental Material of \citeRef{Urichuk_NavierStokesEquations})
\begin{equation}
    \left. \frac{\partial \varepsilon(\lambda)}{\partial \lambda} \right|_{\lambda = \lambdaF} = m \dr{\id}(\lambdaF) .
    \label{e:derivativePseudoEnergyThermal}
\end{equation}

\section{Reformulation of CHD in terms of pressure, bulk velocity and specific entropy}
\label{s:suppCHD}

To facilitate the analysis of the CHD eigenmodes in \cref{s:CHD}, we derive an equivalent formulation of CHD in terms of pressure \( P(x,t) \), bulk velocity \( v(x,t) \), and specific entropy \( s(x,t) \), \cref{e:eulerP,e:eulerV,e:eulerS}.
We start from the hydrodynamic equations for the particle number density \( n(x,t) \), \cref{e:eulerN}, bulk velocity \( v(x,t) \), \cref{e:eulerVAppendix}, and total energy density \( e(x,t) \), \cref{e:eulerE}.

For the change of variables from the total energy density to the specific entropy, we first isolate the internal energy density \( u(x,t) \) by decomposing the total energy density into internal and kinetic contributions~\cite{Bird_TransportPhenomena},
\begin{equation} 
    e(x,t) = u(x,t) + m n(x,t) v^2(x,t) / 2 .
\end{equation}
Using \cref{e:eulerN,e:eulerVAppendix} to eliminate the kinetic contribution then gives~\cite{Bird_TransportPhenomena}
\begin{equation}
    \partial_t u(x,t) + \partial_x ( v(x,t) u(x,t) ) = - P(x,t) \partial_x v(x,t) .
    \label{e:eulerU}
\end{equation}

We next perform a thermodynamic change of variables from the internal energy density to the entropy density \( \sigma(x,t) \). 
The required thermodynamic relations follow from the thermodynamic Euler equation~\cite{Callen_ThermodynamicsIntroductionThermostatistics},
\begin{equation}
    u = T \sigma - P + \mu n ,
    \label{e:eulerEquation}
\end{equation}
expressed per unit length, where the spatial and temporal arguments have been suppressed and \( T \) and \( \mu \) denote the temperature and chemical potential, respectively.
Combining \cref{e:eulerEquation} with the first law of thermodynamics~\cite{Callen_ThermodynamicsIntroductionThermostatistics},
\begin{equation}
    \dd(uL) = T\dd(\sigma L) - P\dd L + \mu \dd(nL) ,
\end{equation}
yields the differential relation
\begin{equation}
    \dd u = T \dd\sigma + \mu\dd n ,
    \label{e:firstLaw}
\end{equation}
and therefore \( (\partial u / \partial n)_{\sigma} = \mu \) and \( (\partial u / \partial \sigma)_{n} = T \).
Applying the chain rule to \( u(x,t) = u( n(x,t), \sigma(x,t) ) \) and employing \cref{e:eulerN,e:eulerU,e:firstLaw}, we can eliminate the internal energy density in favor of the entropy density~\cite{Bird_TransportPhenomena},
\begin{equation}
    \partial_t \sigma(x,t) + \partial_x ( v(x,t) \sigma(x,t) ) = 0 .
    \label{e:eulerSigmaAppendix}
\end{equation}

Finally, we pass from the entropy density to the specific entropy \( s(x,t) = \sigma(x,t) / m n(x,t) \), one of the target variables of the present reformulation.
Using \cref{e:eulerN}, its evolution equation becomes~\cite{Bird_TransportPhenomena}
\begin{equation}
    \partial_t s(x,t) + v(x,t) \partial_x s(x,t) = 0.
    \label{e:eulerSAppendix}
\end{equation}

To complete the reformulation, it remains to replace the particle number density by the pressure.
Expressing the density as \( n(x,t)=n(P(x,t),s(x,t)) \) and combining \cref{e:eulerN,e:eulerSAppendix} yields an evolution equation for the pressure~\cite{Boon_MolecularHydrodynamics},
\begin{equation}
    \partial_t P(x,t) + v(x,t) \partial_x P(x,t) = - m n(x,t) c_s^2(x,t) \partial_x v(x,t) ,
    \label{e:eulerPAppendix}
\end{equation}
where \( c_s^2(x,t) = ( \partial P(x,t) / \partial n(x,t) )_{s(x,t)} / m \)~\cite{Landau_FluidMechanics} denotes the square of the local speed of sound.
This completes the reformulation in terms of the bulk velocity~\eqref{e:eulerVAppendix}, specific entropy~\eqref{e:eulerSAppendix}, and pressure~\eqref{e:eulerPAppendix}.

Linearizing these equations about a homogeneous resting thermal background in a flat potential \( V(x) = \mathrm{const.} \), with 
\begin{align}
    P(x,t) &= P + \delta P(x,t), \\ 
    v(x,t) &= \delta v(x,t), \\
    s(x,t) &= s + \delta s(x,t) ,
\end{align}
yields the equations of motion presented in the main text, \cref{e:eulerP,e:eulerS,e:eulerV}.

\section{Direction of the effective velocity in GHD}
\label{s:suppVEff}

In \cref{s:entropyGHD}, we argued that the absence of a stationary entropy wave in a thermal Lieb-Liniger gas follows from the fact that the effective velocity \( \veff(\lambda) \) vanishes only at a single rapidity \( \lambdaCrit \).
Furthermore, the sign of \( \lambda \) determines the propagation direction of the associated quasiparticle excitations, which forms the basis of the discussion in \cref{s:soundGHD}.
In this section, we prove both statements.

We begin by determining the sign of \( \veff(\lambda) \).
Since the denominator in \cref{e:vEffSupp} is proportional to the density of states~\eqref{e:dressedOne} and therefore strictly positive, the sign of~\( \veff(\lambda) \) is entirely determined by its numerator, the dressed identity \( \dr{\id}(\lambda) \).
As the dressed identity is odd in rapidity, see \cref{e:idOdd} below, it is sufficient to restrict the discussion to \( \lambda > 0 \).

Restricting the dressing equation~\eqref{e:dressingOperator} to odd functions \( g(\lambda) \), we rewrite the integral term as
\begin{equation}
    (\mathcal{I} g)(\lambda) = \int_{0}^{\infty} \frac{\dd\lambda'}{2\pi}\, [ \theta(\lambda, \lambda') - \theta(\lambda, -\lambda') ] \vartheta(\lambda') g(\lambda') ,
\end{equation}
where \( \mathcal{I} \) serves as shorthand for the corresponding integral operator.
Formally, the dressed identity 
\( \dr{\id}(\lambda) = \id(\lambda) + (\mathcal{I}\dr{\id})(\lambda) \)~\eqref{e:dressingOperator}
is then given by~\cite{Kress_LinearIntegralEquations}
\begin{equation}
    \dr{\id}(\lambda) = (( 1 - \mathcal{I} )^{-1} \id)(\lambda) = \sum_{k=0}^{\infty} ( \mathcal{I}^k \id)(\lambda) ,
    \label{e:neumannSeries}
\end{equation}
provided this Neumann series converges. 
To establish this, we note that
\begin{equation}
    \lVert \mathcal{I} \rVert_{\infty}
    = \sup_{\lambda} \int_{0}^{\infty} \frac{\dd\lambda'}{2\pi}\, \Big| [ \theta(\lambda, \lambda') - \theta(\lambda, - \lambda') ] \vartheta(\lambda') \Big| < 1 ,
\end{equation}
so that repeated application of \( \mathcal{I} \) produces successively smaller contributions, ensuring convergence of the Neumann series~\cite{Kress_LinearIntegralEquations}.

Furthermore, \cref{e:scatteringKernel} implies that for \( \lambda, \lambda' > 0 \) the reduced kernel \( \theta(\lambda, \lambda') - \theta(\lambda, -\lambda') > 0 \) is strictly positive.
Consequently, \( \mathcal{I} \) maps positive functions \( g(\lambda) > 0 \) to positive functions \( (\mathcal{I}g)(\lambda) > 0 \).
Since \( \id(\lambda) > 0 \) for \( \lambda > 0 \), every term in the Neumann series \( (\mathcal{I}^k \id)(\lambda) \)~\eqref{e:neumannSeries} is strictly positive, yielding
\begin{equation}
    \text{for } \lambda > 0, \quad \dr{\id}(\lambda) > 0 .
\end{equation}
Together with the odd parity of \( \dr{\id}(\lambda) \), this establishes that \( \dr{\id}(\lambda) \) and \( \lambda \) have the same sign.
Since the denominator of \( \veff(\lambda) \) is strictly positive, the effective velocity inherits the sign of the bare rapidity and vanishes only at \( \lambda = 0 \).
We thus arrive at
\begin{equation}
    \sign(\veff(\lambda)) = \sign(\lambda) , \qquad \veff(\lambda) = 0 \Leftrightarrow \lambda = 0 .
    \label{e:appendixEffVelSign}
\end{equation}
More generally, the effective velocity of the Lieb-Liniger gas is known to vanish at only one rapidity even in generic generalized Gibbs ensembles~\cite{Doyon_DrudeWeightLieb}.

\section{Specific heat capacities and isothermal compressibility of a Lieb-Liniger gas}
\label{s:suppGhdCLCP}

The numerical evaluation of the entropy-wave fraction \( R \), \cref{e:entropyFraction} in \cref{s:entropyGHD}, requires the specific heat capacities at constant length \( c_L \) and at constant pressure \( c_P \), as well as the isothermal compressibility \( \kappa_T \).

For completeness, we summarize the corresponding expressions for the thermal Lieb-Liniger gas from the Supplemental Material of \citeRef{Lebek_NavierStokesEquations}, 
\begin{align}
    c_L =& \frac{1}{T} \frac{\mathcal{C}_{2,2} \mathcal{C}_{0,0} - \mathcal{C}^2_{2,0}}{\mathcal{C}_{0,0} \mathcal{B}_{1,0}} , \label{e:ghdCL} \\
    c_P =& \frac{1}{T} \frac{\mathcal{B}^2_{1,0} \mathcal{C}_{2,2} + \mathcal{B}^2_{2,1} \mathcal{C}_{0,0} - 2 \mathcal{B}_{1,0} \mathcal{B}_{2,1} \mathcal{C}_{2,0}}{\mathcal{B}^3_{1,0}} \label{e:ghdCP} , \\
    \kappa_T =& \frac{1}{m n} \frac{\mathcal{C}_{0,0}}{\mathcal{B}_{1,0}} . \label{e:ghdKappaT}
\end{align}
Here, \( \mathcal{C}_{ij} \) and \( \mathcal{B}_{ij} \) denote the elements of the charge and current susceptibility matrices~\cite{Doyon_DrudeWeightLieb}, respectively,
\begin{align}
    \mathcal{C}_{i,j} =& \intd{\lambda} f_p(\lambda) [ 1 - \vartheta(\lambda) ] \dr[i]{h}(\lambda) \dr[j]{h}(\lambda) , \\
    \mathcal{B}_{i,j} =& \intd{\lambda} f_p(\lambda) [ 1 - \vartheta(\lambda) ] \veff(\lambda) \dr[i]{h}(\lambda) \dr[j]{h}(\lambda) ,
\end{align}
where \( f_p(\lambda) \) is the quasiparticle density, \( \vartheta(\lambda) \) the filling function, and \( \dr[i]{h}(\lambda) \) the dressed single-particle eigenvalue, \cref{e:dressingOperator}.

\section{Approximation of the Luttinger liquid parameter}
\label{s:suppLuttinger}

The low-temperature expressions for the entropy-wave fraction, \cref{e:entropyFractionLuttinger} in \cref{s:entropyGHD}, and the relative spread of effective velocities, \cref{e:ghdLuttinger} in \cref{s:soundGHD}, depend on the Luttinger liquid parameter \( K \).
While these expressions remain valid for the exact value of \( K \), the analytical estimates shown in \cref{f:comparisonMeasures} and the asymptotic expressions~\eqref{e:ghdBogoliubov} and~\eqref{e:ghdTonks} employ the approximation~\eqref{e:luttinger}. 
To validate this approximation, we compare it with numerically exact values of \( K \).

The numerically exact values of \( K \) are obtained from the relation \( K = 4 \pi^2 \hbar^2 f_p^2(\lambdaF) / m^2 \)~\cite{Korepin_QuantumInverseScattering}, where \( f_p(\lambdaF) \) denotes the ground-state quasiparticle density at the Fermi rapidity \( \lambdaF \).
The calculation of \( f_p(\lambdaF) \) follows the procedure described in \citeRef{Lieb_ExactAnalysisInteracting} and implemented in the iFluid package~\cite{Moller_IntroducingIFluidNumerical}.

\begin{figure}[tbp]
    \centering
    \includegraphics[width=8.67cm]{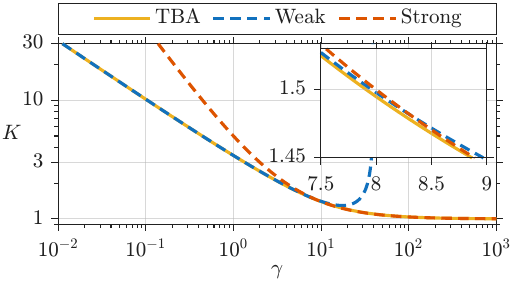}
    \caption{
        Comparison of the numerically exact values of the Luttinger liquid parameter \( K \) (yellow, solid line) with its weakly (dashed, blue line) and strongly (dashed, orange line) interacting approximations entering \cref{e:luttinger}.
        The inset shows the region around \( \gamma \simeq 8 \). 
    }
    \label{f:luttinger}
\end{figure}

\Cref{f:luttinger} compares the numerically exact values of \( K \) with the weakly and strongly interacting approximations entering \cref{e:luttinger}.
Both approximations show good agreement with the numerically exact values within their respective regimes of applicability.
For \( \gamma \lesssim 8 \), the weakly interacting approximation is most suitable, whereas the strongly interacting approximation becomes preferable for \( \gamma \gtrsim 8 \).

\section{Thermal broadening in the Tonks-Girardeau limit}
\label{s:suppTonks}

In \cref{s:soundGHD}, the response kernel for a perturbation of a thermal state, \cref{e:perturbationFilling}, was identified with the familiar thermal broadening of the Fermi edge in the Tonks-Girardeau limit, \( g \to \infty \).
The purpose of this appendix is to establish this correspondence explicitly.

In this limit, the scattering kernel~\eqref{e:scatteringKernel} vanishes and the pseudoenergy~\eqref{e:appendixTBA} reduces to the quasiparticle energy~\eqref{e:bareEnergy}, \( \varepsilon(\lambda) = e(\lambda) \).
The thermal filling function therefore becomes
\begin{equation}
    \vartheta(\lambda) = \frac{1}{1 + \exp[ ( m \lambda^2 / 2 - \mu ) / \kb T ]} ,
\end{equation}
recovering the Fermi-Dirac distribution.
This is consistent with the fact that the Tonks-Girardeau gas consists of impenetrable bosons and admits an exact mapping onto a free Fermi gas~\cite{Girardeau_RelationshipSystemsImpenetrable}.

The response kernel in \cref{s:soundGHD} characterizes the range over which thermal excitations populate states around the Fermi edge.
Since the filling function of a Tonks-Girardeau gas takes the Fermi-Dirac form, this thermal broadening coincides with that of a free Fermi gas.

\section{Parity properties of thermal states in GHD}
\label{s:suppSymmetries}

In \cref{s:soundGHD}, perturbations of the filling function about a thermal equilibrium state are decomposed into left- and right-moving components according to the parities of the equilibrium filling function, the density of states, and the effective velocity with respect to the rapidity. 
The underlying parity properties of thermal states are reviewed in this appendix.

We first note that the quasiparticle energy~\eqref{e:bareEnergy} is even in rapidity, \( e(\lambda) = e(-\lambda) \).
Together with the parity symmetry of the scattering kernel~\eqref{e:scatteringKernelSymmetry}, \cref{e:appendixTBA} implies that the pseudoenergy inherits this symmetry,
\begin{math}
    \varepsilon(\lambda) = \varepsilon(-\lambda)
\end{math}.
The filling function~\eqref{e:thermalFilling} therefore also satisfies
\begin{equation}
    \vartheta(\lambda) = \vartheta(-\lambda) . \label{e:appendixFillingEven}
\end{equation}
Since the self-consistent equation for the density of states~\eqref{e:densityStates} is invariant under simultaneous reversal of both rapidities, the density of states inherits the same parity,
\begin{equation}
    f(\lambda) = f(-\lambda) . \label{e:appendixFEven} 
\end{equation}
Together with \cref{e:dressedOne}, this implies that the dressed constant function is even in rapidity, 
\begin{equation}
    \dr{1}(\lambda) = \dr{1}(-\lambda) .
    \label{e:1Even}
\end{equation}

More generally, let \( g(\lambda) = g(-\lambda) \) be an even function. 
Under the simultaneous sign reversal \( (\lambda,\lambda') \to (-\lambda,-\lambda') \), the dressing equation~\eqref{e:dressingOperator} remains unchanged, since the bare function \( g(\lambda) \), the filling function~\eqref{e:appendixFillingEven}, and the scattering kernel~\eqref{e:scatteringKernelSymmetry} are invariant under this transformation.
Consequently, the dressed function inherits the same parity, \( \dr{g}(-\lambda) = \dr{g}(\lambda) \).
Analogously, for an odd function \( g(\lambda) = - g(-\lambda) \), the transformation changes only the sign of \( g(\lambda) \). 
To recover the original dressing equation up to an overall minus sign, the dressed function must therefore change sign as well, yielding \( \dr{g}(-\lambda) = - \dr{g}(\lambda) \).
In particular, the dressed identity function inherits the odd parity of its bare counterpart,
\begin{equation}
    \dr{\id}(\lambda) = - \dr{\id}(-\lambda) .
    \label{e:idOdd}
\end{equation} 
Since \( \dr{1}(\lambda) \) is even in rapidity, \cref{e:vEffSupp} implies that the effective velocity is odd,
\begin{equation}
    \veff(\lambda) = - \veff(-\lambda) . 
    \label{e:suppVEffOdd}
\end{equation}
Hence, quasiparticles with opposite rapidities propagate with opposite effective velocities.

\section{Linearized charge and current perturbations in GHD}
\label{s:suppLinearisedChargeGHD}

In \cref{s:soundGHD}, we characterize sound propagation in GHD through the linear response of conserved charge and current densities to a filling-function perturbation \( \delta\vartheta(\lambda) \).
In particular, the mean propagation velocity is obtained from the ratio of the induced current-density and particle-density perturbations.
This appendix derives the underlying response relations.

To determine the response of the conserved densities~\eqref{e:ghdCharges} and currents~\eqref{e:ghdCurrent} to a perturbation, we first rewrite them in a form that exposes their dependence on the filling function.
Using \cref{e:fillingFunction,e:vEffSupp,e:dressedOne}, we rewrite both quantities in terms of \( \vartheta(\lambda) \) and dressed functions~\eqref{e:dressingOperator},
\begin{align}
    q_i =& \frac{m}{\hbar} \int \frac{\dd\lambda}{2\pi}\, h_i(\lambda) \vartheta(\lambda) \dr{1}(\lambda) , \\
    j_i =& \frac{m}{\hbar} \int \frac{\dd\lambda}{2\pi}\, h_i(\lambda) \vartheta(\lambda) \dr{\id}(\lambda) ,
\end{align}
where spatial and temporal dependencies have been omitted.
Since the two expressions differ only in the dressed function, it is convenient to treat them simultaneously through the generalized functional
\begin{equation}
    I_{i}[g] = \frac{m}{\hbar} \int \frac{\dd\lambda}{2\pi}\, h_i(\lambda) \vartheta(\lambda) \dr{g}(\lambda) ,
\end{equation}
from which the conserved densities and currents are recovered as \( q_i = I_{i}[1] \) and \( j_i = I_{i}[\id] \), respectively.

The filling-function dependence of \( I_i[g] \) enters through the combination \( \vartheta(\lambda)\dr{g}(\lambda) \), whose variation is
\begin{align}
    &\delta [ \vartheta(\lambda) \dr{g}(\lambda) ] 
    = \dr{g}(\lambda) \delta \vartheta(\lambda) + \vartheta(\lambda) \delta \dr{g}(\lambda) \notag\\
    &= \dr{g}(\lambda) \delta \vartheta(\lambda) + \vartheta(\lambda) \int \frac{\dd\lambda'}{2\pi}\, \theta(\lambda, \lambda') \delta [ \vartheta(\lambda') \dr{g}(\lambda') ] ,
\end{align}
where the second line follows from the variation of the dressing equation~\eqref{e:dressingOperator}.
Dividing by \( \vartheta(\lambda) \) shows that the resulting integral equation has the same form as the dressing equation itself.
Consequently,
\begin{equation}
    \frac{\delta [ \vartheta(\lambda) \dr{g}(\lambda) ] }{\vartheta(\lambda)} = \dr{\left[ \dr{g}(\lambda) \frac{\delta \vartheta(\lambda)}{\vartheta(\lambda)} \right]}(\lambda) ,
\end{equation}
from which the variation of \( \vartheta(\lambda)\dr{g}(\lambda) \) immediately follows.

Substituting this result into \( \delta I_i[g] \) and using the symmetry of the dressing operation~\cite{Doyon_LectureNotesGeneralised}
\begin{equation}
    \intd{\lambda} \chi(\lambda) \vartheta(\lambda) \dr{\eta}(\lambda) = \intd{\lambda} \dr{\chi}(\lambda) \vartheta(\lambda) \eta(\lambda) ,
\end{equation}
we find
\begin{equation}
    \delta I_{i}[g] = \frac{m}{\hbar} \int \frac{\dd\lambda}{2\pi}\, \dr[i]{h}(\lambda) \vartheta(\lambda) \left[ \dr{g}(\lambda) \frac{\delta \vartheta(\lambda)}{\vartheta(\lambda)} \right] .
    \label{e:dressingIntegral}
\end{equation}

For completeness, we prove the symmetry of the dressing equation introduced above, following \citeRef{Liu_UniversalTransportProperties} and using \cref{e:dressingOperator,e:scatteringKernelSymmetry}, 
\begin{align}
    &\intd{\lambda} \dr{\chi}(\lambda) \vartheta(\lambda) \eta(\lambda) \notag\\ 
    =& \intd{\lambda} \dr{\chi}(\lambda) \vartheta(\lambda) \left[ \dr{\eta}(\lambda) - \int \frac{\dd\lambda'}{2\pi}\, \theta(\lambda,\lambda') \vartheta(\lambda') \dr{\eta}(\lambda') \right] \notag\\
    =& \intd{\lambda} \dr{\chi}(\lambda) \vartheta(\lambda) \dr{\eta}(\lambda) \notag\\
    &\quad - \intd{\lambda} \int \frac{\dd\lambda'}{2\pi}\, \dr{\chi}(\lambda) \vartheta(\lambda) \theta(\lambda,\lambda') \vartheta(\lambda') \dr{\eta}(\lambda') \notag\\
    =& \intd{\lambda}\dr{\chi}(\lambda) \vartheta(\lambda) \dr{\eta}(\lambda) \notag\\
    &\quad - \intd{\lambda} \int \frac{\dd\lambda'}{2\pi}\, \dr{\chi}(\lambda') \vartheta(\lambda') \theta(\lambda,\lambda') \vartheta(\lambda) \dr{\eta}(\lambda) \notag\\
    =& \intd{\lambda} \vartheta(\lambda) \dr{\eta}(\lambda) \left[ \dr{\chi}(\lambda) - \int \frac{\dd\lambda'}{2\pi}\, \theta(\lambda,\lambda') \vartheta(\lambda') \dr{\chi}(\lambda') \right] \notag\\
    =& \intd{\lambda} \dr{\eta}(\lambda) \vartheta(\lambda) \chi(\lambda). 
\end{align}

Specializing \cref{e:dressingIntegral} to \( g = 1 \) and \( g = \id \) recovers the charge- and current-density perturbations, respectively,
\begin{align}
    \delta q_i = & \intd{\lambda} \dr[i]{h}(\lambda) f(\lambda) \delta \vartheta(\lambda) \\
    \delta j_i = & \intd{\lambda} \veff(\lambda) \dr[i]{h}(\lambda) f(\lambda) \delta \vartheta(\lambda) ,
\end{align}
where we have reexpressed the result in terms of the density of states~\eqref{e:dressedOne} and effective velocity~\eqref{e:vEffSupp}.

The particle-number density perturbations quoted in the main text, \cref{e:N}, follow from the above expressions for the single-particle eigenvalue \( h(\lambda) = 1 \).

\section{Speed of sound in terms of temperature and density}
\label{s:suppSpeedOfSound}

Assessing the relevance of ballistic broadening in \cref{f:compareGhdChd} of \cref{s:comparison} requires a characteristic propagation velocity, the speed of sound \( c_s \).
Since the thermodynamic EoSs of \citeRef{Kerr_AnalyticThermodynamicProperties} are formulated in terms of the particle number density \( n \) and temperature \( T \), we rewrite the isentropic definition \( c_s^2 = (\partial P / \partial n)_s / m \)~\cite{Landau_FluidMechanics} in terms of these variables.

Performing the corresponding thermodynamic change of variables yields
\begin{equation}
    c_s^2
    = \frac{1}{m} \left( \frac{\partial P}{\partial n} \right)_s
    = \frac{1}{m} \left( \frac{\partial P}{\partial n} \right)_T + \frac{1}{m} \left( \frac{\partial P}{\partial T} \right)_n \left( \frac{\partial T}{\partial n} \right)_s .
    \label{e:speedOfSoundChainRule}
\end{equation}
To eliminate the remaining isentropic derivative, we apply the cyclic relation between \( T \), \( n \), and \( s \)~\cite{Callen_ThermodynamicsIntroductionThermostatistics},
\begin{equation}
    \left( \frac{\partial T}{\partial n} \right)_s
    = - \left( \frac{\partial s}{\partial n} \right)_T \left( \frac{\partial T}{\partial s} \right)_n
    = - \left( \frac{\partial s}{\partial n} \right)_T \frac{T}{c_L} ,
    \label{e:DTDn}
\end{equation}
where \( c_L = T (\partial s / \partial T)_{L,N} \) denotes the specific heat capacity at constant length.
To bring \cref{e:DTDn} into a form consistent with the pressure-based thermodynamic closure used throughout this work, we express the remaining entropy derivative using the identity
\begin{equation}
    \left( \frac{\partial s}{\partial n} \right)_{T} = - \frac{1}{m n^2} \left( \frac{\partial P}{\partial T} \right)_{n} ,
    \label{e:partialDerivativeClaim}
\end{equation}
which we now derive.

The desired relation follows from standard thermodynamic identities.
Combining \cref{e:firstLaw,e:eulerEquation} yields the Gibbs-Duhem relation~\cite{Callen_ThermodynamicsIntroductionThermostatistics},
\begin{equation}
    \dd P = \sigma \dd T + n \dd \mu , 
\end{equation} 
where \( \sigma \) is the entropy density and \( \mu \) the chemical potential.
The pressure derivative appearing in \cref{e:partialDerivativeClaim} then follows:
\begin{equation}
    \left( \frac{\partial P}{\partial T} \right)_{n} 
    = \sigma + n \left( \frac{\partial \mu}{\partial T} \right)_{n} .
    \label{e:appendixDPDT}
\end{equation}
This introduces the additional derivative \( (\partial \mu / \partial T)_n \), which can be related to the entropy through the differential of the free-energy density
\begin{equation}
    \dd f = - \sigma \dd T + \mu \dd n ,
\end{equation}
obtained from \cref{e:firstLaw} and \( f = u - T \sigma \).
The associated Maxwell relation implies
\begin{align}
    \left( \frac{\partial \mu}{\partial T} \right)_{n}
    & = \left( \frac{\partial}{\partial T} \left( \frac{\partial f}{\partial n} \right)_{T} \right)_{n}
    = \left( \frac{\partial}{\partial n} \left( \frac{\partial f}{\partial T} \right)_{n} \right)_{T} \notag\\
    & = - \left( \frac{\partial \sigma}{\partial n} \right)_{T} 
    = - s m - m n \left( \frac{\partial s}{\partial n} \right)_{T} , 
\end{align}
where the final equality follows from \( \sigma = m n s \).
Substituting this result into \cref{e:appendixDPDT} yields \cref{e:partialDerivativeClaim}.

Substituting \cref{e:partialDerivativeClaim} into \cref{e:DTDn} expresses the isentropic derivative \( ( \partial T / \partial n )_s \) in terms of a pressure derivative and \( c_L \), allowing it to be eliminated from \cref{e:speedOfSoundChainRule} and yielding
\begin{equation}
    c_s^2 = \frac{1}{m} \left( \frac{\partial P}{\partial n} \right)_T + \frac{T}{m^2 n^2 c_L} \left( \frac{\partial P}{\partial T} \right)_{n}^2 
    \label{e:suppSpeedOfSound}
\end{equation}
The first term describes the density dependence of the pressure at a fixed temperature, while the second term accounts for the pressure response induced by the temperature increase accompanying an adiabatic compression.

\section{Derivatives of dressed functions and the effective velocity in the ground state}
\label{s:suppDressingDerivative}

In this section, we derive expressions for derivatives of dressed functions and of the effective velocity in the ground state.
These relations follow directly from the ground-state dressing equations and are used in the low-temperature analysis presented in \cref{s:appendixSigmaRel}. 

In the ground state, states with \( |\lambda| \leq \lambdaF \) are occupied and those with \( |\lambda| > \lambdaF \) are empty, where \( \lambdaF \) denotes the Fermi rapidity.
The dressing equation~\eqref{e:dressingOperator} thus simplifies to
\begin{equation}
    \dr{g}(\lambda;\lambdaF) = g(\lambda) + \int_{-\lambdaF}^{\lambdaF} \frac{\dd{\lambda'}}{2\pi} \theta(\lambda,\lambda') \dr{g}(\lambda';\lambdaF) .
    \label{e:dressingOperatore0KSupp}
\end{equation}

We first determine how the dressed function changes when the rapidity at which it is evaluated is varied while the Fermi sea is kept fixed.
Exploiting the symmetry \( \partial_\lambda \theta(\lambda,\lambda') = - \partial_{\lambda'} \theta(\lambda,\lambda') \) of the Lieb-Liniger scattering kernel, \cref{e:scatteringKernel}, integrating by parts, and applying the dressing equation~\eqref{e:dressingOperatore0KSupp} in the final step, we obtain
\begin{widetext}
\begin{align}
    \frac{\partial \dr{g}(\lambda;\lambdaF)}{\partial \lambda} 
    &= \frac{\partial g(\lambda)}{\partial \lambda} - \int_{-\lambdaF}^{\lambdaF} \frac{\dd{\lambda'}}{2\pi} \frac{\partial \theta(\lambda,\lambda')}{\partial \lambda'} \dr{g}(\lambda';\lambdaF) \notag\\
    &= \frac{\partial g(\lambda)}{\partial \lambda} - \left[ \frac{1}{2\pi} \theta(\lambda,\lambda') \dr{g}(\lambda';\lambdaF) \right]_{\lambda'=-\lambdaF}^{\lambda'=\lambdaF} + \int_{-\lambdaF}^{\lambdaF} \frac{\dd{\lambda'}}{2\pi} \theta(\lambda,\lambda') \frac{\partial \dr{g}(\lambda';\lambdaF)}{\partial \lambda'} \notag\\
    &= \dr{[\partial_\lambda g]}(\lambda;\lambdaF) - \frac{1}{2\pi} \dr{\theta}(\lambda,\lambdaF;\lambdaF) \dr{g}(\lambdaF;\lambdaF) + \frac{1}{2\pi} \dr{\theta}(\lambda,-\lambdaF;\lambdaF) \dr{g}(-\lambdaF;\lambdaF) ,
    \label{e:dressingDerivativeLambda}
\end{align}
where we introduced the dressed scattering kernel
\begin{equation}
    \dr{\theta}(\lambda,\lambda';\lambdaF)
    = \theta(\lambda,\lambda') + \int_{-\lambdaF}^{\lambdaF} \frac{\dd{\lambda''}}{2\pi} \theta(\lambda,\lambda'') \dr{\theta}(\lambda'',\lambda';\lambdaF) .
\end{equation}
We next determine how the dressed function changes when the Fermi sea is varied while the point of evaluation is kept fixed.
Identifying the resulting integral equation with the dressing equation yields
\begin{align}
   \frac{\partial \dr{g}(\lambda;\lambdaF)}{\partial \lambdaF} 
    &= \frac{1}{2\pi} \theta(\lambda,\lambdaF) \dr{g}(\lambdaF;\lambdaF) + \frac{1}{2\pi} \theta(\lambda,-\lambdaF) \dr{g}(-\lambdaF;\lambdaF) + \int_{-\lambdaF}^{\lambdaF} \frac{\dd{\lambda'}}{2\pi}  \theta(\lambda,\lambda') \frac{\partial \dr{g}(\lambda';\lambdaF)}{\partial \lambdaF} \notag\\
    &= \frac{1}{2\pi} \dr{\theta}(\lambda,\lambdaF;\lambdaF) \dr{g}(\lambdaF;\lambdaF) + \frac{1}{2\pi} \dr{\theta}(\lambda,-\lambdaF;\lambdaF) \dr{g}(-\lambdaF;\lambdaF) .
    \label{e:dressingDerivativeSea}
\end{align}
\end{widetext}

Finally, the derivative along the Fermi boundary accounts for both the explicit dependence on the Fermi rapidity, \cref{e:dressingDerivativeSea}, and the displacement of the evaluation point, \cref{e:dressingDerivativeLambda}, and yields
\begin{align}
    &\frac{\dd \dr{g}(\lambdaF;\lambdaF)}{\dd \lambdaF} 
    = \left. \frac{\partial \dr{g}(\lambda;\lambdaF)}{\partial \lambdaF} \right|_{\lambda=\lambdaF} 
    + \left. \frac{\partial \dr{g}(\lambda;\lambdaF)}{\partial \lambda} \right|_{\lambda=\lambdaF} \notag\\
    &= \dr{[\partial_\lambda g]}(\lambdaF;\lambdaF) + \frac{1}{\pi} \dr{\theta}(\lambdaF,-\lambdaF;\lambdaF) \dr{g}(-\lambdaF;\lambdaF) .
\end{align}

We now apply the above relations to the effective velocity, \cref{e:vEff}, and make use of the parity properties~\eqref{e:1Even} and~\eqref{e:idOdd}.
At fixed Fermi rapidity, the effective velocity varies near the Fermi boundary as
\begin{equation}
    \left. \frac{\partial \veff(\lambda;\lambdaF)}{\partial \lambda} \right|_{\lambda=\lambdaF}
    = 1 - \frac{1}{\pi} \dr{\theta}(\lambdaF,-\lambdaF;\lambdaF) \veff(\lambdaF;\lambdaF) .
\end{equation}
Varying the Fermi sea at fixed rapidity and then evaluating at the Fermi boundary gives
\begin{equation}
    \left. \frac{\partial \veff(\lambda;\lambdaF)}{\partial \lambdaF} \right|_{\lambda=\lambdaF}
    = - \frac{1}{\pi} \dr{\theta}(\lambdaF,-\lambdaF;\lambdaF) \veff(\lambdaF;\lambdaF) .
\end{equation}
Hence, the effective velocity varies along the Fermi boundary according to
\begin{equation}
    \frac{\dd \veff(\lambdaF;\lambdaF)}{\dd \lambdaF} 
    = 1 - \frac{2}{\pi} \dr{\theta}(\lambdaF,-\lambdaF;\lambdaF) \veff(\lambdaF;\lambdaF) .
\end{equation}
The relations derived in this section agree with those quoted in the Supplemental Material of \citeRef{Urichuk_NavierStokesEquations}.

\section{Derivation of the temperature evolution equation}
\label{s:suppTemperatureEq}

In this section, we derive the temperature evolution equation used in the hydrodynamic simulations shown in \cref{f:compareGhdChd}.

Starting from the evolution equation for the specific entropy \( s(x,t) \), given by \cref{e:eulerSAppendix}, we perform a thermodynamic change of variables to the temperature.
Writing the specific entropy as \( s(x,t) = s(n(x,t),T(x,t)) \), we apply the chain rule and eliminate \( \partial_t n \) using the continuity equation~\eqref{e:eulerN}, yielding
\begin{align}
    \frac{c_L(x,t)}{T(x,t)} [ \partial_t T(x,t) + v(x,t) \partial_x T(x,t)] & \notag\\
    - \left( \frac{\partial s(x,t)}{\partial n(x,t)} \right)_{T(x,t)} n(x,t) \partial_x v(x,t) & = 0 ,
    \label{e:eulerTIntermediate}
\end{align}
where \( c_L(x,t) = T(x,t) (\partial s(x,t) / \partial T(x,t))_{L,n(x,t)} \) denotes the specific heat capacity.
Substituting the thermodynamic identity~\eqref{e:appendixDPDT} into \cref{e:eulerTIntermediate} yields the desired evolution equation for the temperature,
\begin{align}
    m n(x,t) c_L(x,t) [ \partial_t T(x,t) + v(x,t) \partial_x T(x,t)] & \notag\\
    + T(x,t) \left( \frac{\partial P(x,t)}{\partial T(x,t)} \right)_{n(x,t)} \partial_x v(x,t) & = 0 .
\end{align}

\end{document}